\documentclass[conference,letterpaper]{IEEEtran}

\usepackage[utf8]{inputenc} 
\usepackage[T1]{fontenc}
\usepackage{url}
\usepackage{ifthen}
\usepackage{cite}
\usepackage[cmex10]{amsmath} 

\usepackage{amssymb, amsfonts}
\usepackage{xcolor}
\usepackage{bbm}
\usepackage{tikz}

\usetikzlibrary{arrows.meta,positioning}

\newtheorem{theorem}{Theorem}[section]

\newtheorem{lemma}[theorem]{Lemma}
\newtheorem{proposition}[theorem]{Proposition}

\newtheorem{definition}[theorem]{Definition}
\newtheorem{remark}[theorem]{Remark}

\newcommand{\sgn}{{\mathrm{sgn}}}
\newcommand{\csch}{{\mathrm{csch}}}
\newcommand{\arsinh}{{\mathrm{arsinh}}}
\newcommand{\UB}{{\mathrm{UB}}}

\newif\ifarxiv

\arxivtrue    

\begin{document}
\title{Exact Minimax Risk for Locally Private Unbiased Mean Estimation in the High-Privacy Regime}


\author{%
  \IEEEauthorblockN{Hyun-Young~Park, Sun-Moon~Yoon, and Si-Hyeon~Lee}
  \IEEEauthorblockA{
    School of Electrical Engineering, Korea Advanced Institute of Science and Technology\\
    Daejeon, South Korea\\
    Email: \{phy811, ysm4078, sihyeon\}@kaist.ac.kr
  }
}

\maketitle


\begin{abstract}
    We consider unbiased estimation of the empirical mean of bounded scalar data under a local differential privacy (LDP) constraint.
    We characterize the exact minimax mean squared error (MSE) in closed form in the high-privacy regime $0<\epsilon\leq 0.712$.
    For achievability, we propose a class of dithered sign mechanisms motivated by subtractive dithering.
    Each mechanism applies the sign mechanism of Kalinin and Steinberger (2025) with a random threshold and uses both the privatized sign and the chosen threshold to estimate the input.
    We show that every unbiased mechanism in this class has constant pointwise MSE, and minimizing this constant over the threshold distribution yields the optimized dithered sign mechanism.
    For the converse, the constant pointwise MSE reduces the proof of minimax optimality to finding a prior under which the optimized mechanism is Bayes-optimal.
    We identify a candidate among mean-zero priors by requiring that the optimized mechanism and a simple modification preserving privacy and unbiasedness have the same Bayesian MSE.
    Under this prior, we derive a dual lower bound on the Bayesian MSE and show that the optimized mechanism attains it throughout the high-privacy regime.
\end{abstract}


\section{Introduction}
Local differential privacy (LDP) \cite{kasiviswanathan2011can, duchiLocalPrivacyStatistical2013, dwork2014algorithmic} is a standard privacy model for collecting sensitive client data~\cite{erlingsson2014rappor, ding2017collecting, apple2025aggregate_trends}.
Under LDP, each client applies a randomized mechanism before transmission, which allows a server to collect statistics from clients who keep their original data locally.
The privacy parameter $\epsilon$ controls how much the distribution of a report can change when the client's input changes, thereby limiting an adversary's ability to infer sensitive information \cite{kairouzCompositionTheoremDifferential2015, issaOperationalApproachInformation2020}.

LDP mechanisms have been developed for a range of statistical inference
tasks, including mean estimation~\cite{dwork2014algorithmic, bhowmickProtectionReconstructionIts2019, chen20trilemma, duchiLocalPrivacyStatistical2013, duchiMinimaxOptimalProcedures2018, wangCollectingAnalyzingMultidimensional2019, huangInstanceoptimalMeanEstimation2021, asiOptimalAlgorithmsMean2022, langJointPrivacyEnhancement2023, hasirciogluCommunicationEfficientPrivate2024, isikExactOptimalityCommunicationPrivacyUtility2023, nikitaEfficientEstimationGaussian2025} and discrete distribution
estimation~\cite{warner1965randomized, erlingsson2014rappor, wang2017locally, yeOptimalSchemesDiscrete2018, acharyaHadamardResponseEstimating2019, parkExactlyOptimalCommunicationEfficient2024}.
Note that stronger privacy protection requires greater perturbation of the clients' data, reducing the accuracy with which client statistics can be estimated.
Thus, a central question for each task is to optimize the trade-off between privacy and accuracy, characterizing the best accuracy attainable at a given privacy level and identifying a mechanism that attains it.
A substantial body of work has studied this privacy--utility trade-off \cite{duchiMinimaxOptimalProcedures2018, bhowmickProtectionReconstructionIts2019, chen20trilemma, huangInstanceoptimalMeanEstimation2021, asiOptimalAlgorithmsMean2022, isikExactOptimalityCommunicationPrivacyUtility2023, nikitaEfficientEstimationGaussian2025, baekCertifiablyOptimalMechanisms2026}. 
In particular, it was shown that PrivUnit$_2$\cite{bhowmickProtectionReconstructionIts2019, asiOptimalAlgorithmsMean2022} is minimax-optimal for unbiased mean estimation on spherical data.
For Gaussian mean estimation, the sign mechanism \cite{nikitaEfficientEstimationGaussian2025} was shown to be optimal in the high-privacy regime.

In this paper, we study unbiased estimation of the empirical mean of scalar data in a compact interval, with accuracy measured by the worst-case mean squared error (MSE).
This problem arises, for example, in private federated learning when a server estimates the average of a bounded gradient coordinate from privatized client reports~\cite{truexLDPFedFederatedLearning2020, girgisShuffledModelDifferential2021, langJointPrivacyEnhancement2023, hasirciogluCommunicationEfficientPrivate2024}.
Representative LDP mechanisms for scalar mean estimation include the Laplace mechanism \cite{dwork2014algorithmic}, the two-output mechanism of Duchi et al.~\cite{duchiMinimaxOptimalProcedures2018}, and the piecewise mechanism \cite{wangCollectingAnalyzingMultidimensional2019}.
On the converse side, Duchi et al.~\cite{duchiLocalPrivacyStatistical2013} characterized the minimax MSE under LDP up to constant factors for the related problem of estimating a population mean.
Chen et al.~\cite{chen20trilemma} established order-optimal bounds for empirical mean estimation under both LDP and communication constraints.\footnote{
    More generally, Duchi et al.~\cite{duchiLocalPrivacyStatistical2013} studied convex risk minimization over a compact convex domain in $\mathbb{R}^d$, and Chen et al.~\cite{chen20trilemma} considered inputs in the $d$-dimensional Euclidean ball and measured accuracy using the MSE.
}
However, an order-optimal mechanism can still incur an MSE substantially larger than the optimum if the underlying constant is large.
It is therefore of interest to determine the \emph{exact} minimax MSE.
Toward this goal, Baek et al.~\cite{baekCertifiablyOptimalMechanisms2026} recently derived lower and upper bounds on the minimax MSE by solving a finite-dimensional second-order cone program on a discretized input domain.
They also proposed a certified minimum-variance (CMV) mechanism that attains the upper bound. 
The gap between the two bounds thus provides an explicit guarantee on the suboptimality of the CMV mechanism, and this gap vanishes as the input grid is refined. 
However, both the bounds and the mechanism parameters are computed numerically, and certifying a smaller gap generally requires solving a higher-dimensional cone program. 
These results therefore leave open the problem of characterizing the exact minimax MSE in closed form and constructing an explicit mechanism that attains it.

\subsection{Our Contribution}
Our main contribution is to establish the exact minimax MSE for unbiased estimation of the empirical mean of bounded scalar data under $\epsilon$-LDP in the high-privacy regime, $0<\epsilon \leq 0.712$.
For achievability, we propose a class of \textbf{dithered sign mechanisms}.
Our proposed mechanism builds upon the aforementioned sign mechanism \cite{nikitaEfficientEstimationGaussian2025}, an optimal mechanism for Gaussian mean estimation in the high-privacy regime.
The sign mechanism first compares the input $x$ to a fixed threshold $s$ and then applies binary randomized response~\cite{warner1965randomized} to the resulting sign $\sgn(x-s)$.
Our idea is to draw the threshold at random, independently of the input, and use it again together with the privatized sign to reconstruct the input. 
This use of the same randomness in quantization and reconstruction is motivated by subtractive dithering~\cite{schuchmanDitherSignalsTheir1964,grayDitheredQuantizers1993}. 
A useful property of subtractive dithering is that, under suitable conditions, the quantization error is independent of the input. 
We establish a related property for our construction. 
For every unbiased dithered sign mechanism, the pointwise MSE is constant over the input interval. 
We then determine the dither distribution that minimizes this constant to obtain an optimized dithered sign mechanism.

For the converse, we use the fact that a Bayes-optimal mechanism with constant pointwise risk is minimax-optimal~\cite[Cor.~1.5]{lehmannTheoryPointEstimation1998}. 
We therefore seek a prior under which the optimized dithered sign mechanism is Bayes-optimal.
To identify a candidate prior, we consider a simple modification of the optimized dithered sign mechanism that can reduce the Bayesian MSE while preserving both privacy and unbiasedness.
Bayes optimality of the original mechanism requires that the original and modified mechanisms have the same Bayesian MSE, and this condition singles out a candidate among mean-zero priors.
To establish Bayes optimality under this candidate prior, we derive a dual lower bound on the Bayesian MSE.
While linear programming duality has often been used to establish the optimality of LDP mechanisms on finite or discretized input domains~\cite{kairouzExtremalMechanismsLocal2016, nikitaEfficientEstimationGaussian2025}, we formulate the dual directly on the continuous input domain.
Our approach is motivated by the dual formulations of capacity-constrained optimal transport~\cite{kormanDualPotentialsCapacity2015} and martingale optimal transport~\cite{beiglbockCompleteDualityMartingale2017}.
We then identify conditions for equality and verify that they hold for the optimized dithered sign mechanism in the high-privacy regime.

\ifarxiv
The appendices contain the proofs of all propositions and additional details.
\fi

\subsection{Assumptions and Notation}
Throughout this paper, we equip each finite set and each subset of $\mathbb{R}^d$ with its Borel $\sigma$-algebra.
All subsets and functions considered in this paper are assumed to be measurable.
For a measurable space $\mathcal{X}$, let $\mathcal{P}(\mathcal{X})$ denote the set of all probability measures on $\mathcal{X}$.
For a pair of measurable spaces $\mathcal{X},\mathcal{Z}$, let $\mathcal{P}(\mathcal{X} \rightarrow \mathcal{Z})$ be the set of all conditional distributions (i.e., Markov kernels) from $\mathcal{X}$ to $\mathcal{Z}$.
If $P \in \mathcal{P}(\mathbb{R})$ is absolutely continuous, let $f_P$ denote the probability density function (PDF) of $P$.
For a set $\mathcal{X}$ and $(x_1,x_2,\cdots,x_n) \in \mathcal{X}^n$, we denote $x^n=(x_1,x_2,\cdots,x_n)$.

\section{Problem Formulation}
\subsection{General System Model}
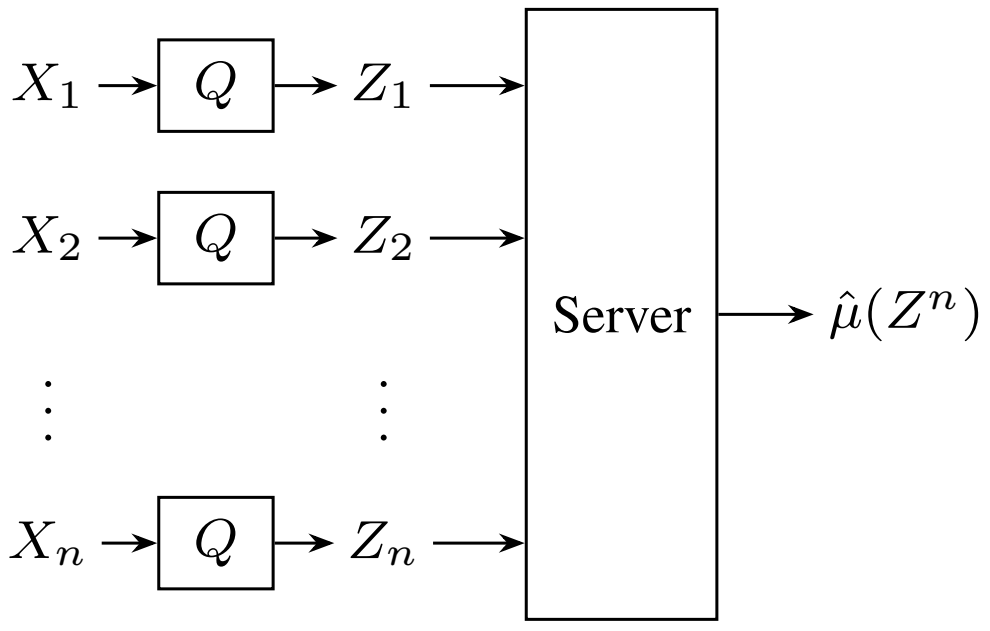
\begin{figure}[htbp]
    \centering
    \resizebox{0.8\linewidth}{!}{
\begin{tikzpicture}[
    x=1mm, y=1mm, font=\footnotesize, line width=.45pt,
    wire/.style={-{Stealth[length=1.35mm,width=1mm]}},
    symbol/.style={inner xsep=.6mm,inner ysep=0pt},
    mech/.style={draw,minimum width=6mm,minimum height=4.8mm,
                 inner sep=0pt}
]
\node[draw,anchor=west,minimum width=10mm,minimum height=32mm,
      inner sep=0pt] (server) at (25.0,0) {Server};

\foreach \idx/\row in {1/12,2/4,n/-12} {
    \node[symbol] (input)  at (0,\row)  {$X_{\idx}$};
    \node[mech]   (q)      at (8.8,\row)  {$Q$};
    \node[symbol] (report) at (17.6,\row) {$Z_{\idx}$};

    \draw[wire] (input.east) -- (q.west);
    \draw[wire] (q.east) -- (report.west);
    \draw[wire] (report.east) -- (server.west |- report);
}
\foreach \col in {0,17.6}
    \node[inner sep=0pt] at (\col,-4) {$\vdots$};

\draw[wire] (server.east) -- ++(5,0)
    node[right,inner xsep=.7mm] {$\hat{\mu}(Z^n)$};
\end{tikzpicture}
    }
    \caption{A mean estimation system under the LDP constraint}
    \label{fig:systemModel}
\end{figure}

We consider locally private mean estimation for one-dimensional data with $n \in \mathbb{N}$ clients and a single server, as depicted in Fig.~\ref{fig:systemModel}.
For each $i \in [n]$, the $i$-th client holds a data value $X_i \in \mathcal{X}$, where $\mathcal{X} \subset \mathbb{R}$ is a compact interval, and the server seeks to estimate the empirical mean $\mu(X^n):=\frac{1}{n}\sum_{i=1}^{n}X_i$.
By translation and scaling, we take $\mathcal{X}=[-1,1]$ without loss of generality.
To protect privacy, the $i$-th client independently privatizes its input $X_i$ using a \textbf{privacy mechanism} $Q \in \mathcal{P}(\mathcal{X} \rightarrow \mathcal{Z})$ for some measurable space $\mathcal{Z}$ and sends the resulting report $Z_i$ to the server.
We require $Q$ to satisfy the $\epsilon$-local differential privacy (LDP) constraint \cite{duchiLocalPrivacyStatistical2013} defined as follows.

\begin{definition}
    For $\epsilon>0$, a conditional distribution $Q \in \mathcal{P}(\mathcal{X} \rightarrow \mathcal{Z})$ is said to satisfy $\epsilon$-LDP if
    \begin{align}
        Q(A|x) \leq e^\epsilon Q(A|x'), \quad \forall A \subset \mathcal{Z}, x,x' \in \mathcal{X}.
    \end{align}
    
    We denote by $\mathcal{P}_\epsilon(\mathcal{X} \rightarrow \mathcal{Z})$ the set of all conditional distributions from $\mathcal{X}$ to $\mathcal{Z}$ that satisfy $\epsilon$-LDP.
\end{definition}

The server aggregates the privatized data $Z^n$ and estimates the mean using an estimator $\hat{\mu}:\mathcal{Z}^n\rightarrow \mathbb{R}$.
We require the pair $(Q,\hat{\mu})$ to be \emph{unbiased} in the sense that
\begin{align}
    \mathbb{E}_Q\left[\hat{\mu}(Z^n)\middle|X^n=x^n\right]=\mu(x^n), \quad \forall x^n \in \mathcal{X}^n.
\end{align}

The estimation error of $(Q,\hat{\mu})$ is measured by the worst-case mean squared error (MSE),
\begin{align}
    \mathcal{R}_n(Q,\hat{\mu})=\sup_{x^n\in\mathcal{X}^n} \mathbb{E}_Q\left[|\hat{\mu}(Z^n)-\mu(x^n) |^2 \middle| X^n=x^n\right].
\end{align}

Accordingly, the minimax MSE under $\epsilon$-LDP is defined as
\begin{multline}
    \mathcal{M}_n(\epsilon)=\\\inf\{\mathcal{R}_n(Q,\hat{\mu}):Q \in \mathcal{P}_\epsilon(\mathcal{X} \rightarrow \mathcal{Z}), \space (Q,\hat{\mu}) \text{ is unbiased}\}.
\end{multline}

\subsection{Reduction to the Single-Client Canonical Scheme}
Following \cite{asiOptimalAlgorithmsMean2022}, we say that $(Q,\hat{\mu})$ is a canonical scheme if
\begin{align}
    \mathcal{Z}=\mathbb{R}, \quad \hat{\mu}(z^n)=\frac{1}{n} \sum_{i=1}^{n}z_i.
\end{align}

Thus, a canonical scheme is determined by a privacy mechanism $Q\in\mathcal{P}(\mathcal{X} \rightarrow \mathbb{R})$ with the output set $\mathbb{R}$, and we simply write $\mathcal{R}_n(Q)=\mathcal{R}_n(Q,\hat{\mu})$ for a canonical scheme.
Also, a canonical scheme $(Q,\hat{\mu})$ is unbiased if and only if
\begin{align}
    \mathbb{E}_{Z \sim Q(\cdot|x)}[Z]=x, \quad \forall x \in \mathcal{X}. \label{eq:canonicalUBCond}
\end{align}

Let $\mathcal{P}_\epsilon^\UB$ denote the set of all $Q\in\mathcal{P}_\epsilon(\mathcal{X}\rightarrow\mathbb{R})$ that satisfy \eqref{eq:canonicalUBCond}.
Then, by arguments similar to those in \cite{asiOptimalAlgorithmsMean2022}, we can show that it suffices to consider unbiased canonical schemes to determine the minimax MSE.
\begin{lemma}\label{lem:reductionCanonical}
    For any $n \in \mathbb{N}$ and $\epsilon>0$, we have
    \begin{align}
        \mathcal{M}_n(\epsilon) = \inf_{Q \in \mathcal{P}_\epsilon^\UB} \mathcal{R}_n (Q). \label{eq:reductionCanonical}
    \end{align}
\end{lemma}

\ifarxiv
The detailed proof of Lemma~\ref{lem:reductionCanonical} is in Appendix~A.
\fi
Note that for all $Q\in\mathcal{P}_\epsilon^\UB$, we have
\begin{align}
    \mathcal{R}_n(Q)=\frac{1}{n}\mathcal{R}_1(Q) = \frac{1}{n} \sup_{x \in \mathcal{X}} \mathbb{E}_{Z \sim Q(\cdot|x)} | Z-x |^2,
\end{align}
and hence $\mathcal{M}_n(\epsilon)=\frac{1}{n}\mathcal{M}_1(\epsilon)$.
Thus, for simplicity, let
\begin{align}
    \mathcal{R}(Q):=\mathcal{R}_1(Q), \quad \mathcal{M}(\epsilon):=\mathcal{M}_1(\epsilon)=\inf_{Q \in \mathcal{P}_\epsilon^\UB} \mathcal{R} (Q).
\end{align}

Our goal is to characterize $\mathcal{M}(\epsilon)$ and identify an optimal mechanism $Q \in \mathcal{P}_\epsilon^\UB$ that attains it.

\section{Main Result}
Our main theorem characterizes the minimax MSE under $\epsilon$-LDP in the high-privacy regime.
\begin{theorem}\label{thm:mainThmOptPUTHighPriv}
    Let $\epsilon_0>0$ be the constant that satisfies
    \begin{align}
        (e^{\epsilon_0}+1)\tanh\left(\frac{e^{\epsilon_0}-1}{e^{\epsilon_0}+1}\right)=1. \label{eq:HighPrivThreshold}
    \end{align}
    
    Then, for every $0<\epsilon \leq \epsilon_0$, we have
    \begin{align}
        \mathcal{M}(\epsilon)=\frac{e^\epsilon+1}{e^\epsilon-1}\coth\left(\frac{e^\epsilon-1}{e^\epsilon+1}\right)-1. \label{eq:optPUTHighPrivacy}
    \end{align}
\end{theorem}

Numerically, $\epsilon_0\approx 0.7123$, so $\eqref{eq:optPUTHighPrivacy}$ holds for every $0<\epsilon\leq 0.712$.
We prove the achievability and converse parts of Theorem~\ref{thm:mainThmOptPUTHighPriv} in Sections~\ref{sec:achievability} and~\ref{sec:converse}, respectively.

\section{Achievability: Dithered Sign Mechanism}\label{sec:achievability}
In this section, we propose a new class of privacy mechanisms called \textbf{dithered sign mechanisms} and show that an optimized dithered sign mechanism achieves
\begin{align}
    \mathcal{R}(Q)=\frac{e^\epsilon+1}{e^\epsilon-1}\coth\left(\frac{e^\epsilon-1}{e^\epsilon+1}\right)-1.
\end{align}

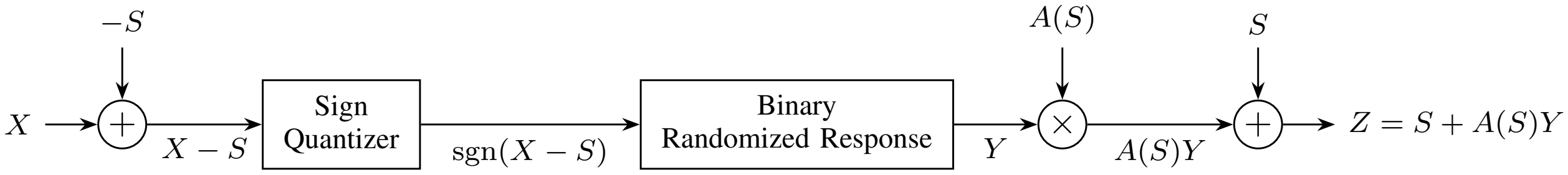
\begin{figure*}[htbp]
    \centering
    \resizebox{0.95\linewidth}{!}{
\begin{tikzpicture}[
    font=\footnotesize,
    line width=.5pt,
    wire/.style={-{Stealth[length=1.7mm,width=1.25mm]}},
    op/.style={draw,circle,minimum size=4.6mm,inner sep=0pt,font=\normalsize},
    block/.style={draw,align=center,minimum height=8.5mm,inner xsep=2mm},
    signal/.style={midway,below=1.2mm,inner sep=0pt}
]
\node (in) {$X$};
\node[op,right=5mm of in] (sub) {$+$};
\node[block,right=11mm of sub] (sign) {Sign\\Quantizer};
\node[block,right=21mm of sign] (rr) {Binary\\Randomized Response};
\node[op,right=8mm of rr] (mul) {$\times$};
\node[op,right=14mm of mul] (add) {$+$};
\node[right=5mm of add] (out) {$Z=S+A(S)Y$};

\draw[wire] (in)   -- (sub);
\draw[wire] (sub)  -- node[signal] {$X-S$} (sign);
\draw[wire] (sign) -- node[signal] {$\operatorname{sgn}(X-S)$} (rr);
\draw[wire] (rr)   -- node[signal] {$Y$} (mul);
\draw[wire] (mul)  -- node[signal] {$A(S)Y$} (add);
\draw[wire] (add)  -- (out);

\foreach \target/\value in {sub/{-S},mul/{A(S)},add/{S}} {
    \node[above=5mm of \target] (aux) {$\value$};
    \draw[wire] (aux) -- (\target);
}
\end{tikzpicture}
    }
    \caption{Visualization of the dithered sign mechanism}
    \label{fig:dithered-sign}
\end{figure*}

The basic building block for the proposed class of mechanisms is the sign mechanism \cite{nikitaEfficientEstimationGaussian2025}.
It applies binary randomized response~\cite{warner1965randomized} to the sign of $x-s$ for a fixed
threshold $s$.
Specifically, let $\sgn(t)=1$ for $t\geq 0$ and $\sgn(t)=-1$ for $t<0$.
Then, the sign mechanism is given as follows.
\begin{definition}{\cite[Eqs.~(5)--(6)]{nikitaEfficientEstimationGaussian2025}}
    Let $\epsilon>0$ be given.
    The \textbf{sign mechanism} with threshold $s \in \mathbb{R}$ is the conditional distribution $Q_{\epsilon,s}^{\sgn} \in \mathcal{P}(\mathbb{R} \rightarrow \{-1,1\})$ given by
    \begin{align}
        Q_{\epsilon,s}^{\sgn}(y|x) = \begin{cases}
                \frac{e^\epsilon}{e^\epsilon+1} & (\text{if } y=\sgn(x-s))\\
                \frac{1}{e^\epsilon+1} & (\text{if } y\neq\sgn(x-s))
            \end{cases}.
    \end{align}
\end{definition}

For every threshold $s$, the sign mechanism satisfies $\epsilon$-LDP by the privacy guarantee of binary randomized response.
With $s$ fixed, however, any two distinct inputs on the same side of $s$ induce the same output distribution, so an estimator based on the privatized sign must have the same expectation at both inputs. 
This precludes unbiased estimation over $\mathcal{X}$.
The idea behind our construction is to draw a \emph{random} threshold and use both the threshold and the privatized sign to estimate the input.
The formal definition of the proposed mechanism is as follows.
\begin{definition}\label{def:dithSignMech}
    Let $\epsilon>0$ be given.
    A \textbf{dithered sign mechanism} is a privacy mechanism $Q_{\epsilon, \nu, A} \in \mathcal{P}(\mathcal{X} \rightarrow \mathbb{R})$ parametrized by
    \begin{itemize}
        \item a \emph{dither distribution} $\nu \in \mathcal{P}((-1,1))$ that is absolutely continuous and has a PDF satisfying $f_{\nu}(s)>0$ for all $s \in (-1,1)$, and
        \item an \emph{amplitude function} $A:(-1,1) \rightarrow \mathbb{R}_+$ that satisfies $\mathbb{E}_{S \sim \nu} [A(S)] < \infty$.
    \end{itemize}
    
    Given $X$, $Q_{\epsilon, \nu, A}$ generates $Z \sim Q_{\epsilon, \nu,A}(\cdot|X)$ as follows:
        \begin{enumerate}
        \item First, draw a random dither $S \sim \nu$ independently of $X$.
        \item Next, apply the sign mechanism to $X$ with threshold $S$
        to obtain $Y\in\{-1,1\}$. 
        Thus,
        \begin{align}
            P_{Y|S,X}(y|s,x) = \begin{cases}
                \frac{e^\epsilon}{e^\epsilon+1} & (\text{if } y=\sgn(x-s))\\
                \frac{1}{e^\epsilon+1} & (\text{if } y\neq\sgn(x-s))
            \end{cases}.
        \end{align}
        \item Finally, let $Z=S+A(S)Y$.
    \end{enumerate}
\end{definition}

This construction admits a subtractive dithering interpretation~\cite{schuchmanDitherSignalsTheir1964,grayDitheredQuantizers1993},
as visualized in Fig.~\ref{fig:dithered-sign}.
The dither $-S$ is added to $X$ before sign quantization. 
After applying binary randomized response, we scale the privatized sign $Y$ by $A(S)$ and subtract the same dither $-S$, yielding $Z=S+A(S)Y$.
Since $S$ is independent of $X$, the sign mechanism satisfies $\epsilon$-LDP for each realization of $S$, and $Z$ is a function of $(S,Y)$, it follows that $Q_{\epsilon, \nu, A}$ satisfies $\epsilon$-LDP.

\begin{remark}
    In practice, the clients can generate their dithers independently using randomness shared with the server.
    Each client then sends only the bit $Y$, and the server reconstructs $Z$ from $(S,Y)$. 
    This gives a public-coin implementation with one bit of communication per client.
\end{remark}

The following proposition characterizes unbiasedness within this class.
\begin{proposition}\label{prop:DithSignUBCond}
    $Q_{\epsilon, \nu,A} \in \mathcal{P}_\epsilon^\UB$ if and only if
    \begin{enumerate}
        \item $\mathbb{E}_{\nu} [S]=0$, and
        \item for almost every $s \in (-1,1)$, we have
    \end{enumerate}
    \begin{align}
        A(s)=\frac{e^\epsilon + 1}{2(e^\epsilon - 1) f_{\nu}(s)}.
    \end{align}
\end{proposition}

This implies that the amplitude function $A$ is determined by a mean-zero dither distribution $\nu$ for unbiasedness, and thus we simply write $Q_{\epsilon, \nu}$ for $Q_{\epsilon, \nu, A}$ when $\mathbb{E}_{\nu} [S]=0$ and $A(s)=\frac{e^\epsilon + 1}{2(e^\epsilon - 1) f_{\nu}(s)}$.

The next proposition shows that every unbiased dithered sign mechanism has constant pointwise MSE over $\mathcal{X}$.
A similar property holds for classical subtractive dithering, where the quantization error is independent of the input signal under certain conditions~\cite{schuchmanDitherSignalsTheir1964,grayDitheredQuantizers1993}.

\begin{proposition}\label{prop:dithSignMSE}
    Let $Q_{\epsilon, \nu}$ be an unbiased dithered sign mechanism.
    Then, for every $x \in \mathcal{X}$, we have
    \begin{multline}
        \mathbb{E}_{Z \sim Q_{\epsilon, \nu}(\cdot|x)} | Z-x |^2 =\\ \int_{-1}^{1} \left[s^2 f_\nu(s) + \frac{(e^\epsilon+1)^2}{4(e^\epsilon-1)^2 f_\nu(s)}\right]ds - 1.
    \end{multline}
    Thus, we have
    \begin{align}
        \mathcal{R}(Q_{\epsilon, \nu})= \int_{-1}^{1} \left[s^2 f_\nu(s) + \frac{(e^\epsilon+1)^2}{4(e^\epsilon-1)^2 f_\nu(s)}\right]ds - 1. \label{eq:MSEDithSignMech}
    \end{align}
\end{proposition}

By minimizing \eqref{eq:MSEDithSignMech} over $\nu$, we obtain the optimized dithered sign mechanism whose MSE matches \eqref{eq:optPUTHighPrivacy}.
This completes the achievability proof.
\begin{proposition}\label{prop:optimizedDithSign}
    Let $\epsilon>0$ be given.
    Let $\nu_\epsilon^* \in \mathcal{P}((-1,1))$ be the probability measure with PDF\footnote{
    Since $\int{(1/\sqrt{s^2+\lambda_\epsilon})}ds=\arsinh(s/\sqrt{\lambda_\epsilon})+C$, we can see that $\int_{-1}^{1} f_{\nu_\epsilon^*}(s)ds=1$.
    Also, since $f_{\nu_\epsilon^*}$ is an even function, $\mathbb{E}_{\nu_\epsilon^*}[S]=0$ holds.
    }
    \begin{align}
       f_{\nu_\epsilon^*}(s) = \frac{e^\epsilon+1}{2(e^\epsilon-1)\sqrt{s^2+\lambda_\epsilon}}, \quad s \in (-1,1),
    \end{align}
    where
    \begin{align}
        \lambda_\epsilon := \csch^2\left(\frac{e^\epsilon-1}{e^\epsilon+1}\right). \label{eq:defLambda}
    \end{align}
    
    Then, for any unbiased dithered sign mechanism $Q_{\epsilon, \nu}$, we have $\mathcal{R}(Q_{\epsilon, \nu}) \geq \mathcal{R}(Q_{\epsilon, \nu_\epsilon^*})$.
    The MSE of $Q_{\epsilon, \nu_\epsilon^*}$ is
    \begin{align}
        \mathcal{R}(Q_{\epsilon, \nu_\epsilon^*}) = \frac{e^\epsilon+1}{e^\epsilon-1}\coth\left(\frac{e^\epsilon-1}{e^\epsilon+1}\right)-1.
    \end{align}
\end{proposition}

\section{Converse}\label{sec:converse}
In this section, we prove $\mathcal{M}(\epsilon) \geq \mathcal{R}(Q_{\epsilon, \nu_\epsilon^*})$ for all $0<\epsilon \leq \epsilon_0$.
For simplicity, we write $Q_\epsilon^*=Q_{\epsilon, \nu_\epsilon^*}$ and let
\begin{align}
    f_\epsilon^* (s) := \frac{e^\epsilon+1}{2(e^\epsilon-1)\sqrt{s^2+\lambda_\epsilon}}, \quad A_\epsilon^* (s) = \sqrt{s^2+\lambda_\epsilon}
\end{align}
denote the dither density and amplitude function of $Q_\epsilon^*$, respectively.

\subsection{Sufficiency of Bayes Optimality and a Candidate Prior}
The Bayesian MSE gives a standard lower bound on the worst-case MSE \cite{lehmannTheoryPointEstimation1998}.
For any prior distribution $\pi \in \mathcal{P}(\mathcal{X})$, the Bayesian MSE of $Q \in \mathcal{P}(\mathcal{X} \rightarrow \mathbb{R})$ is
\begin{align}
    \mathcal{R}(Q;\pi) := \mathbb{E}_{X\sim\pi, Z\sim Q(\cdot|X)} |Z-X|^2. \label{eq:defBayesMSE}
\end{align}

Accordingly, we denote the optimal Bayesian MSE among unbiased $\epsilon$-LDP mechanisms by
\begin{align}
    \mathcal{M}(\epsilon;\pi):=\inf_{Q \in \mathcal{P}_\epsilon^\UB} \mathcal{R}(Q;\pi).
\end{align}

Then, we have
\begin{align}
      \mathcal{R}(Q) \geq \mathcal{R}(Q;\pi), \quad \mathcal{M}(\epsilon) \geq \mathcal{M}(\epsilon;\pi). \label{eq:minmaxBoundByBayes}
\end{align}

Also, by Proposition~\ref{prop:dithSignMSE}, $Q_\epsilon^*$ has constant pointwise MSE,  which implies $\mathcal{R}(Q_\epsilon^*;\pi)=\mathcal{R}(Q_\epsilon^*)$ for every $\pi \in \mathcal{P}(\mathcal{X})$.
Thus, by the same argument as in \cite[Cor.~1.5]{lehmannTheoryPointEstimation1998},
it suffices to show that there exists a prior $\pi$ under which $Q_\epsilon^*$ is Bayes-optimal (i.e., $\mathcal{M}(\epsilon;\pi)= \mathcal{R}(Q_\epsilon^*;\pi)$),
because this implies
\begin{align}
    \mathcal{M}(\epsilon) &\geq \mathcal{M}(\epsilon;\pi) = \mathcal{R}(Q_\epsilon^*;\pi) =\mathcal{R}(Q_\epsilon^*).\label{eq:BayesOptImpliesMinimax}
\end{align}

We first identify a candidate prior in this subsection and prove that $Q_\epsilon^*$ is Bayes-optimal under this prior in the next subsection.
To this end, for each $\pi \in \mathcal{P}(\mathcal{X})$, we construct an alternative mechanism $\tilde{Q}_{\epsilon,\pi} \in \mathcal{P}_\epsilon^\UB$ such that $\mathcal{R}(\tilde{Q}_{\epsilon,\pi};\pi) \leq \mathcal{R}(Q_\epsilon^*;\pi)$.
Thus, equality is necessary for $Q_\epsilon^*$ to be Bayes-optimal under $\pi$.
Moreover, motivated by the symmetry of the problem, we look for a \emph{mean-zero} prior satisfying this equality. 
We show that this condition singles out a unique such prior, which we denote by $\pi_\epsilon^*$.

\begin{definition}
    Let us define $\pi_\epsilon^* \in \mathcal{P}(\mathcal{X})$ as follows:
    It is a mixture of an absolutely continuous distribution on $(-1,1)$ and point masses at $\pm 1$.
    Its interior density is given as
    \begin{align}
        g_\epsilon(x) = \frac{\lambda_\epsilon (e^\epsilon+1)}{2(e^\epsilon-1)(x^2+\lambda_\epsilon)^{3/2}}, \quad x \in (-1,1),
    \end{align}
    where $\lambda_\epsilon=\csch^2\left(\frac{e^\epsilon-1}{e^\epsilon+1}\right)$ as in \eqref{eq:defLambda}.
    In other words, for every measurable set $A \subset (-1,1)$, we have $\pi_\epsilon^*(A)=\int_A g_\epsilon(x)dx$.
    The interior mass is
    \begin{align}
        \pi_\epsilon^*((-1,1))=\kappa_\epsilon&:=\frac{e^\epsilon+1}{e^\epsilon-1}\tanh\left(\frac{e^\epsilon-1}{e^\epsilon+1}\right). \label{eq:defKappa}
    \end{align}
    
    The remaining mass is split equally between the two endpoints, so
    \begin{align}
        \pi_{\epsilon}^*(\{-1\})&=\pi_{\epsilon}^*(\{1\})=\frac{1-\kappa_\epsilon}{2}.
    \end{align}
\end{definition}

\begin{lemma}
    Let $\pi \in \mathcal{P}(\mathcal{X})$ be given. 
    If $\mathbb{E}_\pi[X]=0$ and $\mathcal{M}(\epsilon;\pi)= \mathcal{R}(Q_\epsilon^*;\pi)$, then we must have $\pi=\pi_\epsilon^*$.
\end{lemma}
\begin{IEEEproof}
    Let $S$, $Y$, and $Z$ be generated under $Q_\epsilon^*$ with $X\sim\pi$ as in Definition~\ref{def:dithSignMech}.
    Although $Q_\epsilon^*$ is unbiased at every input, its reconstruction error $Z-X$ may have a nonzero mean conditional on the dither $S$.
    This suggests defining an alternative mechanism $\tilde{Q}_{\epsilon,\pi}$ with output
    \begin{align}
        \tilde{Z}_\pi = Z-b_\pi(S), \qquad
        b_\pi(s) := \mathbb{E}[Z-X\mid S=s].
    \end{align}
    
    Since $S$ is independent of $X$, for every $x \in \mathcal{X}$, we have
    \begin{align}
        &\mathbb{E}[b_\pi(S)|X=x]=\mathbb{E}[b_\pi(S)]=\mathbb{E}[Z-X]\\
        =&\mathbb{E}[\mathbb{E}[Z-X|X]]=\mathbb{E}[X-X]=0.
    \end{align}
    
    Thus, we have
    \begin{align}
        \mathbb{E}[\tilde{Z}_\pi|X=x]=\mathbb{E}[Z|X=x]=x,
    \end{align}
    implying that $\tilde{Q}_{\epsilon,\pi}$ is unbiased. 
    $\tilde{Q}_{\epsilon,\pi}$ also satisfies $\epsilon$-LDP since $\tilde{Z}_\pi$ is a function of $(S,Y)$. 
    Thus, we have $\tilde{Q}_{\epsilon,\pi} \in \mathcal{P}_\epsilon^\UB$.
    Furthermore, by the orthogonality of conditional expectation, we have
    \begin{align}
        \mathcal{R}(Q_\epsilon^*;\pi) &= \mathbb{E}[(Z-X)^2] \\
        &= \mathbb{E}\left[ b_\pi(S)^2 \right] + \mathbb{E}[(Z-X-b_{\pi}(S))^2]\\
        &= \mathbb{E}\left[ b_\pi(S)^2 \right] + \mathcal{R}(\tilde{Q}_{\epsilon,\pi};\pi).
    \end{align}
    
    Thus, we have $\mathcal{R}(\tilde{Q}_{\epsilon,\pi};\pi) \leq \mathcal{R}(Q_\epsilon^*;\pi)$, with equality if and only if $b_\pi(S)=0$ almost surely.
    Now, a straightforward calculation shows that for every $s \in (-1,1)$, we have
    \begin{multline}
        b_\pi(s) =\\ \frac{\sqrt{s^2+\lambda_\epsilon}(e^\epsilon-1)}{e^\epsilon+1}(1-2\Pr_\pi (X<s))+s-\mathbb{E}_\pi[X]. \label{eq:correctionImprovement}
    \end{multline}

    \ifarxiv
    The detailed derivation of \eqref{eq:correctionImprovement} is in Appendix~D.
    \fi
    Thus, if $b_\pi(S)=0$ almost surely and $\mathbb{E}_\pi[X]=0$, the following identity holds for almost every $s\in(-1,1)$.
    \begin{align}
        \Pr_\pi [X<s] = \frac{1}{2} + \frac{(e^\epsilon+1)s}{2(e^\epsilon-1)\sqrt{s^2+\lambda_\epsilon}}.
    \end{align}
    
    Since both sides are left-continuous in $s$ and the dither has positive density on $(-1,1)$, this identity holds for every $s\in(-1,1)$.
    Differentiating the right-hand side gives the interior density $g_\epsilon$, and taking the one-sided limits at the endpoints gives mass $(1-\kappa_\epsilon)/2$ at each of $\pm1$.
    Thus, $\pi_\epsilon^*$ is the unique mean-zero prior under which $Q_\epsilon^*$ and $\tilde{Q}_{\epsilon,\pi}$ have the same Bayesian MSE.
    Since $\mathcal{R}(\tilde{Q}_{\epsilon,\pi};\pi) = \mathcal{R}(Q_\epsilon^*;\pi)$ is necessary for $\mathcal{M}(\epsilon;\pi)= \mathcal{R}(Q_\epsilon^*;\pi)$, it follows that $\mathbb{E}_\pi[X]=0$ and $\mathcal{M}(\epsilon;\pi)=\mathcal{R}(Q_\epsilon^*;\pi)$ together imply $\pi=\pi_\epsilon^*$.
\end{IEEEproof}

\begin{remark}
    By the same argument, we can show that for any mechanism $Q \in \mathcal{P}_\epsilon^\UB$ with output $Z$ and $\mathcal{R}(Q;\pi)<\infty$, if $S$ is generated independently of the input and the joint release $(S,Z)$ satisfies $\epsilon$-LDP, then the modified mechanism $\tilde{Q}_\pi$ with output $\tilde{Z}_\pi=Z-\mathbb{E}_\pi[Z-X\mid S]$ belongs to $\mathcal{P}_\epsilon^\UB$ and satisfies $\mathcal{R}(\tilde{Q}_\pi;\pi) \leq \mathcal{R}(Q;\pi)$, with equality if and only if $\mathbb{E}_\pi[Z-X\mid S]=0$ almost surely.
    In particular, this applies to mechanisms that satisfy $\epsilon$-LDP conditional on the shared randomness $S$.
\end{remark}

\subsection{Proof of Bayes Optimality via a Dual Formulation}

To establish Bayes optimality under $\pi_\epsilon^*$, we first derive a dual lower bound on $\mathcal{M}(\epsilon;\pi)$ for an arbitrary prior $\pi$ and give complementary slackness conditions under which the bound is tight.
\begin{proposition}[Weak Duality]\label{prop:weakDual}
    Let $\pi \in \mathcal{P}(\mathcal{X})$ be given.
    We define the dual value by
    \begin{align}
        \tilde{\mathcal{M}}(\epsilon;\pi):= \sup_{(\varphi,\psi)\in \mathcal{D}_{\epsilon,\pi}} \int_{\mathcal{X}} (\varphi(x)+x\psi(x))d\pi(x),
    \end{align}
    where $\mathcal{D}_{\epsilon,\pi}$ is the set of all pairs $(\varphi,\psi)$ of bounded measurable functions $\varphi,\psi:\mathcal{X} \rightarrow \mathbb{R}$ such that the function 
    $\xi_{\varphi,\psi}(x,z):=(z-x)^2 - \varphi(x)-z\psi(x)$
    satisfies
        \begin{align}
            \int_{\mathcal{X}} \min(\xi_{\varphi,\psi}(x,z),e^\epsilon \xi_{\varphi,\psi}(x,z))d\pi(x) \geq 0, \quad \forall z \in \mathbb{R}.
        \end{align}
        
    Then, we have $\mathcal{M}(\epsilon;\pi) \geq \tilde{\mathcal{M}}(\epsilon;\pi)$.
\end{proposition}

\pagebreak

\begin{proposition}[Complementary Slackness]\label{prop:compSlackness}
    Let $\pi \in \mathcal{P}(\mathcal{X})$ be given.
    Suppose that $Q\in\mathcal{P}_\epsilon^\UB$ and $(\varphi,\psi)\in \mathcal{D}_{\epsilon,\pi}$ satisfy the following two conditions:
    \begin{itemize}
        \item \texttt{(CS1)} For each $x \in \mathcal{X}$, let
            \begin{align}
                H_{x}^{\varphi,\psi} &= \{z \in \mathbb{R}:\xi_{\varphi,\psi}(x,z)<0\},\\
                L_{x}^{\varphi,\psi} &= \{z \in \mathbb{R}:\xi_{\varphi,\psi}(x,z)>0\}. 
            \end{align}
            Then, for $(\pi\times \pi)$-almost every $(x,x') \in \mathcal{X}^2$, we have
            \begin{align}
                Q(H_{x}^{\varphi,\psi} \cap L_{x'}^{\varphi,\psi}|x)=e^\epsilon Q(H_{x}^{\varphi,\psi} \cap L_{x'}^{\varphi,\psi}|x').
            \end{align}
        \item \texttt{(CS2)} For any fixed $x_0 \in \mathcal{X}$, the following holds for $Q(\cdot|x_0)$-almost every $z$:
        \begin{align}
            \int_{\mathcal{X}} \min(\xi_{\varphi,\psi}(x,z),e^\epsilon \xi_{\varphi,\psi}(x,z))d\pi(x) = 0.
        \end{align}
    \end{itemize}
    Then, we have
    \begin{multline}
        \mathcal{M}(\epsilon;\pi)=\tilde{\mathcal{M}}(\epsilon;\pi)\\=\mathcal{R}(Q;\pi)=\int_{\mathcal{X}} (\varphi(x)+x\psi(x))d\pi(x).\label{eq:strongDuality}
    \end{multline}
    
    In other words, $Q$ and $(\varphi,\psi)$ are optimal for the primal and dual problems, respectively, and there is no duality gap.
\end{proposition}

We now apply these conditions with $\pi=\pi_\epsilon^*$ and $Q=Q_\epsilon^*$.
By finding feasible dual variables for which \texttt{(CS1)}--\texttt{(CS2)} hold, we prove the Bayes optimality of $Q_\epsilon^*$ under $\pi_\epsilon^*$.

\begin{proposition}\label{prop:dualVarRepr}
    Suppose that $0<\epsilon \leq \epsilon_0$, where $\epsilon_0$ is defined in \eqref{eq:HighPrivThreshold}.
    Let us define $\varphi_\epsilon^*,\psi_\epsilon^*:\mathcal{X} \rightarrow \mathbb{R}$ by
    \begin{align}
        \varphi_\epsilon^*(x) &= \begin{cases}
            x^2+\lambda_\epsilon & (\text{if }x \in (-1,1))\\
            1-\lambda_\epsilon\frac{1+\kappa_\epsilon}{1-\kappa_\epsilon} & (\text{if }x \in \{1,-1\})
        \end{cases},\\
        \psi_\epsilon^*(x) &= \begin{cases}
            0 & (\text{if }x \in (-1,1))\\
            2x\left(\frac{\lambda_\epsilon \kappa_\epsilon}{1-\kappa_\epsilon}-1\right) & (\text{if }x \in \{1,-1\})
        \end{cases},
    \end{align}
    where $\lambda_\epsilon$ and $\kappa_\epsilon$ are defined in \eqref{eq:defLambda} and \eqref{eq:defKappa}, respectively.
    Then $(\varphi_\epsilon^*,\psi_\epsilon^*) \in \mathcal{D}_{\epsilon,\pi_\epsilon^*}$, and \texttt{(CS1)}--\texttt{(CS2)} of Proposition~\ref{prop:compSlackness} hold for $\pi=\pi_\epsilon^*$, $Q=Q_\epsilon^*$, and $(\varphi,\psi)=(\varphi_\epsilon^*,\psi_\epsilon^*)$.
\end{proposition}

As a corollary, we have $\mathcal{M}(\epsilon;\pi_\epsilon^*) = \mathcal{R}(Q_\epsilon^*;\pi_\epsilon^*)$.
Together with \eqref{eq:BayesOptImpliesMinimax}, this completes the converse.

\section{Conclusion}
We characterized the exact minimax MSE for unbiased estimation of the empirical mean of bounded scalar data under $\epsilon$-LDP in the high-privacy regime.
We proposed a class of dithered sign mechanisms that draw a random threshold independently of the input, apply the sign mechanism with that threshold, and reconstruct the input from the threshold and the privatized sign.
We proved that an optimized dithered sign mechanism is minimax-optimal by identifying a prior under which it attains a dual lower bound on the Bayesian MSE.

A natural direction for future work is to characterize the minimax risk and identify optimal mechanisms for larger values of $\epsilon$, for other input domains such as $d$-dimensional balls and cubes, or for other loss functions such as $\ell_p$ losses.
Extensions to high-dimensional input domains may be particularly relevant to private federated learning, where training large-scale models often involves averaging high-dimensional client updates.

\section*{Acknowledgment}
ChatGPT (GPT-6 Astra, GPT-6.2 Astra, and GPT-6.3 Astra) was used to assist in the search for an optimal mechanism and in developing the proof of its minimax optimality.
It was also used to improve the language and readability of the manuscript.
The authors independently verified the mathematical arguments and critically reviewed the relevant literature.
The authors take full responsibility for the validity and originality of the results.


\bibliographystyle{IEEEtran}
\bibliography{IEEEabrv, refs}

\begin{thebibliography}{10}
\providecommand{\url}[1]{#1}
\csname url@samestyle\endcsname
\providecommand{\newblock}{\relax}
\providecommand{\bibinfo}[2]{#2}
\providecommand{\BIBentrySTDinterwordspacing}{\spaceskip=0pt\relax}
\providecommand{\BIBentryALTinterwordstretchfactor}{4}
\providecommand{\BIBentryALTinterwordspacing}{\spaceskip=\fontdimen2\font plus
\BIBentryALTinterwordstretchfactor\fontdimen3\font minus \fontdimen4\font\relax}
\providecommand{\BIBforeignlanguage}[2]{{%
\expandafter\ifx\csname l@#1\endcsname\relax
\typeout{** WARNING: IEEEtran.bst: No hyphenation pattern has been}%
\typeout{** loaded for the language `#1'. Using the pattern for}%
\typeout{** the default language instead.}%
\else
\language=\csname l@#1\endcsname
\fi
#2}}
\providecommand{\BIBdecl}{\relax}
\BIBdecl

\bibitem{kasiviswanathan2011can}
S.~P. Kasiviswanathan, H.~K. Lee, K.~Nissim, S.~Raskhodnikova, and A.~Smith, ``What can we learn privately?'' \emph{SIAM J. Comput.}, vol.~40, no.~3, pp. 793--826, 2011.

\bibitem{duchiLocalPrivacyStatistical2013}
J.~C. Duchi, M.~I. Jordan, and M.~J. Wainwright, ``Local privacy and statistical minimax rates,'' in \emph{Proc. IEEE 54th Annu. Symp. Found. Comput. Sci.}, Oct. 2013, pp. 429--438.

\bibitem{dwork2014algorithmic}
C.~Dwork and A.~Roth, ``The algorithmic foundations of differential privacy,'' \emph{Found. Trends Theor. Comput. Sci.}, vol.~9, no. 3--4, pp. 211--407, 2014.

\bibitem{erlingsson2014rappor}
{\'U}.~Erlingsson, V.~Pihur, and A.~Korolova, ``{RAPPOR}: Randomized aggregatable privacy-preserving ordinal response,'' in \emph{Proc. 2014 ACM SIGSAC Conf. Comput. Commun. Secur.}, 2014, pp. 1054--1067.

\bibitem{ding2017collecting}
B.~Ding, J.~Kulkarni, and S.~Yekhanin, ``Collecting telemetry data privately,'' in \emph{Proc. Adv. Neural Inf. Process. Syst.}, vol.~30, 2017, pp. 3571--3580.

\bibitem{apple2025aggregate_trends}
\BIBentryALTinterwordspacing
{Apple Machine Learning Research}, ``Understanding aggregate trends for {Apple Intelligence} using differential privacy,'' Apple Machine Learning Research blog, Apr. 2025. [Online]. Available: \url{https://machinelearning.apple.com/research/differential-privacy-aggregate-trends}
\BIBentrySTDinterwordspacing

\bibitem{kairouzCompositionTheoremDifferential2015}
P.~Kairouz, S.~Oh, and P.~Viswanath, ``The composition theorem for differential privacy,'' in \emph{Proc. 32nd Int. Conf. Mach. Learn.}, Jul. 2015, pp. 1376--1385.

\bibitem{issaOperationalApproachInformation2020}
I.~Issa, A.~B. Wagner, and S.~Kamath, ``An operational approach to information leakage,'' \emph{{IEEE} Trans. Inf. Theory}, vol.~66, no.~3, pp. 1625--1657, Mar. 2020.

\bibitem{bhowmickProtectionReconstructionIts2019}
A.~Bhowmick, J.~Duchi, J.~Freudiger, G.~Kapoor, and R.~Rogers, ``Protection against reconstruction and its applications in private federated learning,'' Jun. 2019, \textit{arXiv:1812.00984}.

\bibitem{chen20trilemma}
W.-N. Chen, P.~Kairouz, and A.~\"{O}zg\"{u}r, ``Breaking the communication-privacy-accuracy trilemma,'' in \emph{Proc. Adv. Neural Inf. Process. Syst.}, vol.~33, 2020, pp. 3312--3324.

\bibitem{duchiMinimaxOptimalProcedures2018}
J.~C. Duchi, M.~I. Jordan, and M.~J. Wainwright, ``Minimax optimal procedures for locally private estimation,'' \emph{J. Am. Stat. Assoc.}, vol. 113, no. 521, pp. 182--201, Jan. 2018.

\bibitem{wangCollectingAnalyzingMultidimensional2019}
N.~Wang, X.~Xiao, Y.~Yang, J.~Zhao, S.~C. Hui, H.~Shin, J.~Shin, and G.~Yu, ``Collecting and analyzing multidimensional data with local differential privacy,'' in \emph{Proc. IEEE 35th Int. Conf. Data Eng. (ICDE)}, Apr. 2019, pp. 638--649.

\bibitem{huangInstanceoptimalMeanEstimation2021}
Z.~Huang, Y.~Liang, and K.~Yi, ``Instance-optimal mean estimation under differential privacy,'' in \emph{Proc. Adv. Neural Inf. Process. Syst.}, vol.~34, 2021, pp. 25\,993--26\,004.

\bibitem{asiOptimalAlgorithmsMean2022}
H.~Asi, V.~Feldman, and K.~Talwar, ``Optimal algorithms for mean estimation under local differential privacy,'' in \emph{Proc. 39th Int. Conf. Mach. Learn.}, Jul. 2022, pp. 1046--1056.

\bibitem{langJointPrivacyEnhancement2023}
N.~Lang, E.~Sofer, T.~Shaked, and N.~Shlezinger, ``Joint privacy enhancement and quantization in federated learning,'' \emph{{IEEE} Trans. Signal Process.}, vol.~71, pp. 295--310, 2023.

\bibitem{hasirciogluCommunicationEfficientPrivate2024}
B.~Has{\i}rc{\i}o{\u g}lu and D.~G{\"u}nd{\"u}z, ``Communication efficient private federated learning using dithering,'' in \emph{Proc. 2024 IEEE Int. Conf. Acoust. Speech Signal Process. (ICASSP)}, Apr. 2024, pp. 7575--7579.

\bibitem{isikExactOptimalityCommunicationPrivacyUtility2023}
B.~Isik, W.-N. Chen, A.~{\"O}zg{\"u}r, T.~Weissman, and A.~No, ``Exact optimality of communication-privacy-utility tradeoffs in distributed mean estimation,'' in \emph{Proc. Adv. Neural Inf. Process. Syst.}, vol.~36, Dec. 2023, pp. 37\,761--37\,785.

\bibitem{nikitaEfficientEstimationGaussian2025}
N.~Kalinin and L.~Steinberger, ``Efficient estimation of a {Gaussian} mean with local differential privacy,'' in \emph{Proc. 28th Int. Conf. Artif. Intell. Stat.}, May 2025, pp. 118--126.

\bibitem{warner1965randomized}
S.~L. Warner, ``Randomized response: A survey technique for eliminating evasive answer bias,'' \emph{J. Am. Stat. Assoc.}, vol.~60, no. 309, pp. 63--69, 1965.

\bibitem{wang2017locally}
T.~Wang, J.~Blocki, N.~Li, and S.~Jha, ``Locally differentially private protocols for frequency estimation,'' in \emph{Proc. 26th USENIX Secur. Symp. (USENIX Secur. 17)}, 2017, pp. 729--745.

\bibitem{yeOptimalSchemesDiscrete2018}
M.~Ye and A.~Barg, ``Optimal schemes for discrete distribution estimation under locally differential privacy,'' \emph{{IEEE} Trans. Inf. Theory}, vol.~64, no.~8, pp. 5662--5676, Aug. 2018.

\bibitem{acharyaHadamardResponseEstimating2019}
J.~Acharya, Z.~Sun, and H.~Zhang, ``Hadamard response: Estimating distributions privately, efficiently, and with little communication,'' in \emph{Proc. 22nd Int. Conf. Artif. Intell. Stat.}, Apr. 2019, pp. 1120--1129.

\bibitem{parkExactlyOptimalCommunicationEfficient2024}
H.-Y. Park, S.-H. Nam, and S.-H. Lee, ``Exactly optimal and communication-efficient private estimation via block designs,'' \emph{{IEEE} J. Select. Areas Inf. Theory}, vol.~5, pp. 123--134, 2024.

\bibitem{baekCertifiablyOptimalMechanisms2026}
I.~Baek, M.~Kim, and Y.~D. Chung, ``Certifiably optimal mechanisms for numerical data under local differential privacy,'' Nov. 2026, \textit{arXiv:2510.11116}.

\bibitem{truexLDPFedFederatedLearning2020}
S.~Truex, L.~Liu, K.-H. Chow, M.~E. Gursoy, and W.~Wei, ``{LDP-Fed}: Federated learning with local differential privacy,'' in \emph{Proc. 3rd ACM Int. Workshop Edge Syst. Anal. Netw.}, May 2020, pp. 61--66.

\bibitem{girgisShuffledModelDifferential2021}
A.~Girgis, D.~Data, S.~Diggavi, P.~Kairouz, and A.~T. Suresh, ``Shuffled model of differential privacy in federated learning,'' in \emph{Proc. 24th Int. Conf. Artif. Intell. Stat.}, Apr. 2021, pp. 2521--2529.

\bibitem{schuchmanDitherSignalsTheir1964}
L.~Schuchman, ``Dither signals and their effect on quantization noise,'' \emph{{IEEE} Trans. Commun. Technol.}, vol.~12, no.~4, pp. 162--165, Dec. 1964.

\bibitem{grayDitheredQuantizers1993}
R.~M. Gray and T.~G. Stockham, ``Dithered quantizers,'' \emph{{IEEE} Trans. Inf. Theory}, vol.~39, no.~3, pp. 805--812, May 1993.

\bibitem{lehmannTheoryPointEstimation1998}
E.~L. Lehmann and G.~Casella, \emph{Theory of Point Estimation}, 2nd~ed., ser. Springer Texts in Statistics.\hskip 1em plus 0.5em minus 0.4em\relax New York: Springer, 1998.

\bibitem{kairouzExtremalMechanismsLocal2016}
P.~Kairouz, S.~Oh, and P.~Viswanath, ``Extremal mechanisms for local differential privacy,'' \emph{J. Mach. Learn. Res.}, vol.~17, no.~17, pp. 1--51, 2016.

\bibitem{kormanDualPotentialsCapacity2015}
J.~Korman, R.~J. McCann, and C.~Seis, ``Dual potentials for capacity constrained optimal transport,'' \emph{Calc. Var. Partial Differ. Equ.}, vol.~54, no.~1, pp. 573--584, Sep. 2015.

\bibitem{beiglbockCompleteDualityMartingale2017}
M.~Beiglb{\"o}ck, M.~Nutz, and N.~Touzi, ``Complete duality for martingale optimal transport on the line,'' \emph{Ann. Probability}, vol.~45, no.~5, pp. 3038--3074, Sep. 2017.

\end{thebibliography}

\ifarxiv

\newpage

\appendices
\section*{Additional References}
References cited only in the appendices are listed below.

\begin{itemize}
    \item[{[A1]}] M. Sion, ``On general minimax theorems,'' \textit{Pacific J. Math.}, vol. 8, no. 1,  pp. 171--176, Mar. 1958.
\end{itemize}

\section{Proof of Lemma~\ref{lem:reductionCanonical}}
Since $\mathcal{M}_n(\epsilon) \leq \inf_{Q \in \mathcal{P}_\epsilon^\UB} \mathcal{R}_n(Q)$ holds by definition, it remains to prove the reverse inequality.
To this end, fix an unbiased pair $(Q,\hat{\mu})$ of a privacy mechanism $Q \in \mathcal{P}_\epsilon(\mathcal{X} \rightarrow \mathcal{Z})$ and an estimator $\hat{\mu}:\mathcal{Z}^n \rightarrow \mathbb{R}$.
We need to show that
\begin{align}
    \mathcal{R}_n(Q,\hat{\mu}) \geq \inf_{\bar{Q} \in \mathcal{P}_\epsilon^\UB} \mathcal{R}_n (\bar{Q}).
\end{align}

Without loss of generality, we assume $\mathcal{R}_n(Q,\hat{\mu})<\infty$.
We first establish the following lemma by adapting the argument in \cite[Lemma~A.1]{asiOptimalAlgorithmsMean2022}.

\begin{lemma}\label{lem:canonicalReductionBayes}
    For any prior distribution $\pi \in \mathcal{P}(\mathcal{X})$, 
    there exist privacy mechanisms $\bar{Q}_{\pi,i} \in \mathcal{P}_\epsilon^\UB$, $i \in [n]$, such that if the pairs $(X_i,Z_i)$, $i \in [n]$, are i.i.d. with $X_i \sim \pi$ and $Z_i \sim Q(\cdot|X_i)$, then
    \begin{align}
        \mathbb{E}\left[|\hat{\mu}(Z^n)-\mu(X^n) |^2 \right] \geq \frac{1}{n^2}\sum_{i=1}^{n}\mathcal{R}(\bar{Q}_{\pi, i};\pi).\label{eq:canonicalReductionBayes}
    \end{align}
\end{lemma}
\begin{IEEEproof}[Proof of Lemma~\ref{lem:canonicalReductionBayes}]
    We first construct an unbiased privacy mechanism $\bar{Q}_{\pi,i}$ for each $i \in [n]$.
    Given $X_i=x_i \in \mathcal{X}$, $\bar{Q}_{\pi,i}$ generates $\bar{Z}_i \sim \bar{Q}_{\pi, i} (\cdot|x_i)$ as follows:
    \begin{enumerate}
        \item Let $Z_i \sim Q(\cdot|x_i)$.
        \item Generate the pairs $(X_j,Z_j)$, $j \in [n]\setminus\{i\}$, independently of one another and of $(X_i,Z_i)$, with $X_j \sim \pi$ and $Z_j \sim Q(\cdot|X_j)$.
        \item Then, let
            \begin{align}
                \bar{Z}_i := n\mathbb{E}[\hat{\mu}(Z^n) | Z_i] - (n-1)\mathbb{E}_{X \sim \pi}[X].
            \end{align}
    \end{enumerate}
    
    Since $\bar{Z}_i$ is a function of $Z_i$, $\bar{Q}_{\pi,i}$ satisfies $\epsilon$-LDP by
    the post-processing property.
    Moreover, by the unbiasedness of $(Q,\hat{\mu})$, for every $x_i \in \mathcal{X}$, we have
    \begin{align}
        &\mathbb{E}[\bar{Z}_i \mid X_i=x_i] \\
         =& n\mathbb{E}[\hat{\mu}(Z^n) \mid X_i=x_i]
        -(n-1)\mathbb{E}_\pi[X] \\
         =& n\mathbb{E}[\mu(X^n) \mid X_i=x_i]
        -(n-1)\mathbb{E}_\pi[X] \\
         =& x_i.
    \end{align}
    
    Hence, $\bar{Q}_{\pi,i} \in \mathcal{P}_\epsilon^\UB$.
    We now prove \eqref{eq:canonicalReductionBayes}.
    From now on, suppose that the pairs $(X_i,Z_i)$, $i \in [n]$, are i.i.d. as in the statement of the lemma, and define $\bar{Z}_i$ as above.
    Note that
    \begin{align}
        \mathcal{R}(\bar{Q}_{\pi, i};\pi) = \mathbb{E}[|\bar{Z}_i - X_i |^2].
    \end{align}
    
    For each $i \in [n]$, let
    \begin{align}
        M_{i} := n\mathbb{E}\left[
        \hat{\mu}(Z^n)-\mu(X^n) \mid X^i,Z^i
        \right].
    \end{align}
    By the unbiasedness of $(Q,\hat{\mu})$, we have $\mathbb{E}[M_i]=0$ for all $i \in [n]$.
    Setting $M_0:=0$, we see from the law of iterated expectations that $(M_i)_{i=0}^n$ is a martingale with respect to the filtration generated by $(X_i,Z_i)_{i=1}^n$.
    Thus, by the orthogonality of the martingale differences, we have
    \begin{align}
        n^2\mathbb{E}\left[|\hat{\mu}(Z^n)-\mu(X^n)|^2\right]  &= \mathbb{E}[M_n^2]\\
        &= \sum_{i=1}^n
        \mathbb{E}[(M_i-M_{i-1})^2].
    \end{align}
    
    To relate the martingale differences to the estimation errors of $\bar{Q}_{\pi,i}$, observe that
    \begin{align}
        & \mathbb{E}[M_i-M_{i-1} \mid X_i,Z_i] \\
        =& n\mathbb{E}\left[\hat{\mu}(Z^n)-\mu(X^n) \mid X_i,Z_i\right] \\
        =& n\mathbb{E}[\hat{\mu}(Z^n) \mid Z_i] - X_i - (n-1)\mathbb{E}_\pi[X] \\
        =& \bar{Z}_i-X_i,
    \end{align}
    where the first equality follows from the law of iterated expectations and the fact that $M_{i-1}$ is independent of $(X_i,Z_i)$ and has zero mean, and the second equality follows from the independence of the pairs $(X_j,Z_j)$, $j \in [n]$.
    Hence, we have
    \begin{align}
        & n^2\mathbb{E}\left[|\hat{\mu}(Z^n)-\mu(X^n)|^2\right] \\
        = & \sum_{i=1}^n\mathbb{E}[(M_i-M_{i-1})^2] \\
        \geq & \sum_{i=1}^n \mathbb{E}\left[\left|\mathbb{E}[M_i-M_{i-1} \mid X_i,Z_i]\right|^2 \right] \\
         = & \sum_{i=1}^n \mathbb{E}[|\bar{Z}_i-X_i|^2] \\
         = &\sum_{i=1}^n \mathcal{R}(\bar{Q}_{\pi,i};\pi),
    \end{align}
    where the inequality follows from Jensen's inequality.
    This establishes \eqref{eq:canonicalReductionBayes} and completes the proof.
\end{IEEEproof}

Now, since the Bayesian MSE is a lower bound on the worst-case MSE, Lemma~\ref{lem:canonicalReductionBayes} implies that, for any $\pi \in \mathcal{P}(\mathcal{X})$,
\begin{align}
    \mathcal{R}_n(Q, \hat{\mu}) \geq & \frac{1}{n^2}\sum_{i=1}^{n}\mathcal{R}(\bar{Q}_{\pi, i};\pi)\\
     \geq & \frac{1}{n} \min_{i \in [n]} \mathcal{R}(\bar{Q}_{\pi, i};\pi)\\
     \geq & \frac{1}{n} \inf_{\bar{Q} \in \mathcal{P}_\epsilon^\UB} \mathcal{R}(\bar{Q};\pi).
\end{align}

Taking the supremum over $\pi \in \mathcal{P}(\mathcal{X})$, we obtain
\begin{align}
    \mathcal{R}_n(Q, \hat{\mu}) \geq \frac{1}{n} \sup_{\pi \in \mathcal{P}(\mathcal{X})}\inf_{\bar{Q} \in \mathcal{P}_\epsilon^\UB} \mathcal{R}(\bar{Q};\pi).
\end{align}

Now, following \cite{baekCertifiablyOptimalMechanisms2026}, we consider a discretized version of the problem.
Let $\mathcal{G}$ be the collection of all finite subsets of $\mathcal{X}$ that contain both endpoints $-1$ and $1$.
For each $G \in \mathcal{G}$, let $\mathcal{P}_\epsilon^{\UB,G}$ be the set of all privacy mechanisms $\bar{Q} \in \mathcal{P}_\epsilon(G \rightarrow \mathbb{R})$ that have only finitely many possible outputs and satisfy $\mathbb{E}_{Z \sim \bar{Q}(\cdot|x)}[Z]=x$ for every $x \in G$.
Then, for any $\bar{Q} \in \mathcal{P}_\epsilon^\UB$, applying \cite[Lemma~3]{baekCertifiablyOptimalMechanisms2026} to the restriction of $\bar{Q}$ to $G$ yields a mechanism $\bar{Q}_G \in \mathcal{P}_\epsilon^{\UB,G}$ such that
\begin{align}
    \mathbb{E}_{Z \sim \bar{Q}(\cdot|x)} [|Z-x|^2] \geq \mathbb{E}_{Z \sim \bar{Q}_G(\cdot|x)} [|Z-x|^2]
\end{align}
for every $x \in G$.
In particular, for any $\pi \in \mathcal{P}(G)$, we have
\begin{align}
    \inf_{\bar{Q} \in \mathcal{P}_\epsilon^\UB} \mathcal{R}(\bar{Q};\pi) \geq& \inf_{\bar{Q} \in \mathcal{P}_\epsilon^{\UB,G}} \mathcal{R}(\bar{Q};\pi),
\end{align}
where $\mathcal{R}(\bar{Q};\pi)$ for $\bar{Q} \in \mathcal{P}_\epsilon^{\UB,G}$ and $\pi \in \mathcal{P}(G)$ is defined analogously to \eqref{eq:defBayesMSE}.
Hence, we have
\begin{align}
    &\sup_{\pi \in \mathcal{P}(\mathcal{X})}\inf_{\bar{Q} \in \mathcal{P}_\epsilon^\UB} \mathcal{R}(\bar{Q};\pi) \\
    \geq& \sup_{G \in \mathcal{G}} \sup_{\pi \in \mathcal{P}(G)}\inf_{\bar{Q} \in \mathcal{P}_\epsilon^\UB} \mathcal{R}(\bar{Q};\pi)\\
    \geq & \sup_{G \in \mathcal{G}} \sup_{\pi \in \mathcal{P}(G)} \inf_{\bar{Q} \in \mathcal{P}_\epsilon^{\UB,G}} \mathcal{R}(\bar{Q};\pi).
\end{align}

For each $G \in \mathcal{G}$, let
\begin{align}
    \mathcal{M}(\epsilon,G) := \sup_{\pi \in \mathcal{P}(G)} \inf_{\bar{Q} \in \mathcal{P}_\epsilon^{\UB,G}} \mathcal{R}(\bar{Q};\pi).
\end{align}

Note that for each $\pi \in \mathcal{P}(G)$ and $\bar{Q} \in \mathcal{P}_\epsilon^{\UB,G}$, we have
\begin{align}
    \mathcal{R}(\bar{Q};\pi) = \sum_{x \in G} \pi(x) \mathbb{E}_{Z \sim \bar{Q}(\cdot|x)} [|Z-x|^2],
\end{align}
and the set of risk vectors
\begin{align}
    \left\{\left(\mathbb{E}_{Z \sim \bar{Q}(\cdot|x)} [|Z-x|^2]\right)_{x \in G} : \bar{Q} \in \mathcal{P}_\epsilon^{\UB,G}\right\}
    \subset \mathbb{R}^{|G|}
\end{align}
is convex, since $\mathcal{P}_\epsilon^{\UB,G}$ is closed under finite mixtures.
Moreover, $\mathcal{P}(G)$ is a compact convex set, and $\mathcal{R}(\bar{Q};\pi)$ is a continuous bilinear function of the risk vector and the probability vector associated with $\pi$.
Thus, by Sion's minimax theorem~[A1], we have
\begin{align}
    \mathcal{M}(\epsilon,G) = &\sup_{\pi \in \mathcal{P}(G)} \inf_{\bar{Q} \in \mathcal{P}_\epsilon^{\UB,G}} \mathcal{R}(\bar{Q};\pi) \\
    = & \inf_{\bar{Q} \in \mathcal{P}_\epsilon^{\UB,G}} \sup_{\pi \in \mathcal{P}(G)} \mathcal{R}(\bar{Q};\pi)\\
    = & \inf_{\bar{Q} \in \mathcal{P}_\epsilon^{\UB,G}} \max_{x \in G} \mathbb{E}_{Z \sim \bar{Q}(\cdot|x)} [|Z-x|^2].
    \label{eq:minimaxFiniteGrid}
\end{align}

Finally, by \cite[Lemmas~6 and~7]{baekCertifiablyOptimalMechanisms2026}, for any $\bar{Q} \in \mathcal{P}_\epsilon^{\UB,G}$, there exists a privacy mechanism $\breve{Q} \in \mathcal{P}_\epsilon^\UB$ such that
\begin{align}
    \mathcal{R}(\breve{Q}) \leq \max_{x \in G} \mathbb{E}_{Z \sim \bar{Q}(\cdot|x)} [|Z-x|^2] + \frac{(\Delta(G))^2}{4},
\end{align}
where $\Delta(G)$ is the maximum distance between adjacent grid points.
Hence, we have
\begin{align}
   \mathcal{M}(\epsilon,G) \geq  \inf_{\bar{Q} \in \mathcal{P}_\epsilon^{\UB}} \mathcal{R} (\bar{Q}) - \frac{(\Delta(G))^2}{4},
\end{align}
and thus
\begin{align}
    \mathcal{R}_n(Q, \hat{\mu}) \geq& \frac{1}{n}\sup_{G \in \mathcal{G}} \left(\inf_{\bar{Q} \in \mathcal{P}_\epsilon^{\UB}} \mathcal{R} (\bar{Q}) - \frac{(\Delta(G))^2}{4}\right)\\
    & = \frac{1}{n}\inf_{\bar{Q} \in \mathcal{P}_\epsilon^{\UB}} \mathcal{R} (\bar{Q}) - \inf_{G \in \mathcal{G}} \frac{(\Delta(G))^2}{4n}.
\end{align}
Since $\mathcal{G}$ contains arbitrarily fine grids, we have
\begin{align}
    \inf_{G \in \mathcal{G}}\Delta(G)=0.
\end{align}

Thus, we obtain
\begin{align}
    \mathcal{R}_n(Q, \hat{\mu}) \geq \frac{1}{n}\inf_{\bar{Q} \in \mathcal{P}_\epsilon^{\UB}} \mathcal{R} (\bar{Q}) = \inf_{\bar{Q} \in \mathcal{P}_\epsilon^{\UB}} \mathcal{R}_n (\bar{Q}),
\end{align}
which completes the proof of Lemma~\ref{lem:reductionCanonical}.

\section{Proofs of Propositions in Section~\ref{sec:achievability}}
\subsection{Proof of Proposition~\ref{prop:DithSignUBCond}}
Given $X$, suppose that $S$, $Y$, and $Z$ are generated under $Q_{\epsilon,\nu,A}(\cdot|X)$ as in Definition~\ref{def:dithSignMech}.
By the law of total expectation and the independence of $S$ and $X$, we have
\begin{align}
    \mathbb{E}[Z|X=x] &=\mathbb{E}[\mathbb{E}[Z|S,X=x]|X=x]\\
    &= \int \mathbb{E}[Z|S=s,X=x] d\nu(s).
\end{align}
Here, $\mathbb{E}[Z|S=s,X=x]$ can be calculated as follows:
\begin{align}
    &\mathbb{E}[Z|S=s,X=x] \\
    = & (s+A(s)) \frac{e^\epsilon \mathbbm{1}(x \geq s) + \mathbbm{1}(x < s)}{e^\epsilon+1} \nonumber\\
    & + (s-A(s)) \frac{e^\epsilon \mathbbm{1}(x < s) + \mathbbm{1}(x \geq s)}{e^\epsilon+1}\\
    = & s + \frac{(e^\epsilon-1)A(s)}{e^\epsilon+1} \left(\mathbbm{1}(x \geq s)-\mathbbm{1}(x < s) \right). \label{eq:expZcondOnSX}
\end{align}

Hence, we have
\begin{multline}
    \mathbb{E}[Z|X=x] =\\
     \mathbb{E}[S]+ \frac{e^\epsilon-1}{e^\epsilon+1}\left(\int_{-1}^{x} A(s)d\nu(s) - \int_{x}^{1}A(s)d\nu(s)\right). \label{eq:dithSignPointMSE}
\end{multline}

\subsubsection{Proof of the `if' part}
Suppose that $\mathbb{E}[S]=0$ and $A(s)=\frac{e^\epsilon + 1}{2(e^\epsilon - 1) f_{\nu}(s)}$ for almost every $s \in (-1,1)$.
Then, for every $x \in \mathcal{X}$, we have
\begin{align}
    \int_{-1}^{x} A(s)d\nu(s) &= \frac{e^\epsilon+1}{2(e^\epsilon-1)} (x+1),\\
    \int_{x}^{1}A(s)d\nu(s) &= \frac{e^\epsilon+1}{2(e^\epsilon-1)} (1-x).
\end{align}
Hence, from \eqref{eq:dithSignPointMSE}, it is clear that $\mathbb{E}[Z|X=x]=x$.
This proves that $Q_{\epsilon, \nu,A}$ is unbiased.

\subsubsection{Proof of the `only if' part}
Conversely, suppose that $Q_{\epsilon, \nu,A}$ is unbiased.
Evaluating \eqref{eq:dithSignPointMSE} at $x=\pm 1$ and using the unbiasedness of $Q_{\epsilon,\nu,A}$, we obtain
\begin{align}
    1 &= \mathbb{E}[S]+\frac{e^\epsilon-1}{e^\epsilon+1} \mathbb{E}[A(S)],\\
    -1 &= \mathbb{E}[S]-\frac{e^\epsilon-1}{e^\epsilon+1}\mathbb{E}[A(S)],
\end{align}
which implies $\mathbb{E}[S]=0$.
Furthermore, since $A$ is integrable with respect to $\nu$, the right-hand side of \eqref{eq:dithSignPointMSE} is absolutely continuous in $x$.
Thus, by differentiating both sides of $\mathbb{E}[Z|X=x]=x$, we obtain
\begin{align}
    \frac{2(e^\epsilon-1)}{e^\epsilon+1}A(x)f_\nu(x) = 1
\end{align}
for almost every $x \in (-1,1)$, which implies
\begin{align}
    A(x)=\frac{e^\epsilon+1}{2(e^\epsilon-1)f_\nu(x)}
\end{align}
for almost every $x \in (-1,1)$.

\subsection{Proof of Proposition~\ref{prop:dithSignMSE}}
Let $A(s)=\frac{e^\epsilon + 1}{2(e^\epsilon - 1) f_{\nu}(s)}$.
As in the proof of Proposition~\ref{prop:DithSignUBCond}, given $X$, let $S$, $Y$, and $Z$ be generated under $Q_{\epsilon,\nu}(\cdot|X)$ as in Definition~\ref{def:dithSignMech}.
Then, we have
\begin{multline}
    \mathbb{E}[|Z-x|^2|X=x] =\\
    \int \mathbb{E}[|Z-x|^2|S=s,X=x]d\nu(s).
\end{multline}

Using the conditional distribution of $Y$ given $S=s$ and $X=x$, we obtain
\begin{align}
    &\mathbb{E}[|Z-x|^2|S=s,X=x] \\
    = &(s+A(s)-x)^2 \frac{e^\epsilon \mathbbm{1}(x \geq s) + \mathbbm{1}(x < s)}{e^\epsilon+1} \nonumber\\
    &+ (s-A(s)-x)^2 \frac{e^\epsilon \mathbbm{1}(x < s) + \mathbbm{1}(x \geq s)}{e^\epsilon+1}\\
    = & (s-x)^2+A(s)^2 \nonumber \\
    & + \frac{2(e^\epsilon-1)A(s)(s-x)}{e^\epsilon+1} \left(\mathbbm{1}(x \geq s)-\mathbbm{1}(x < s) \right)\\
    = & (s-x)^2+A(s)^2 \nonumber \\
    & + \frac{(s-x)}{f_\nu(s)} \left(\mathbbm{1}(x \geq s)-\mathbbm{1}(x < s) \right).
\end{align}

Since $\mathbb{E}[S]=0$ and $\int d\nu(s)=1$, we have
\begin{align}
    \int (s-x)^2 d\nu(s) = \int_{-1}^{1} s^2 f_\nu(s)ds + x^2. \label{eq:dithSignMSEFactor1}
\end{align}

Next, we have
\begin{align}
    \int A(s)^2 d\nu(s) &= \int_{-1}^{1} \frac{(e^\epsilon+1)^2}{4(e^\epsilon-1)^2 (f_\nu(s))^2}f_\nu(s)ds\\
    &= \int_{-1}^{1} \frac{(e^\epsilon+1)^2}{4(e^\epsilon-1)^2 f_\nu (s)}ds. \label{eq:dithSignMSEFactor2}
\end{align}

Finally, we have
\begin{align}
    &\int \frac{(s-x)}{f_\nu(s)} \left(\mathbbm{1}(x \geq s)-\mathbbm{1}(x < s) \right) d\nu(s)\\
    =& \int_{-1}^{x} (s-x)ds - \int_{x}^{1} (s-x)ds\\
    =& \left[\frac{1}{2}(s-x)^2\right]_{s=-1}^{x} - \left[\frac{1}{2}(s-x)^2\right]_{s=x}^{1}\\
    =& \frac{1}{2} \left(-(-1-x)^2-(1-x)^2\right)\\
    =& -x^2-1. \label{eq:dithSignMSEFactor3}
\end{align}

Combining \eqref{eq:dithSignMSEFactor1}, \eqref{eq:dithSignMSEFactor2}, and \eqref{eq:dithSignMSEFactor3}, we obtain
\begin{multline}
    \int \mathbb{E}[|Z-x|^2|S=s,X=x]d\nu(s) = \\
    \int_{-1}^{1} \left[s^2 f_\nu(s) + \frac{(e^\epsilon+1)^2}{4(e^\epsilon-1)^2 f_\nu(s)}\right]ds - 1,
\end{multline}
which proves Proposition~\ref{prop:dithSignMSE}.

\subsection{Proof of Proposition~\ref{prop:optimizedDithSign}}
Let $Q_{\epsilon,\nu}$ be an arbitrary unbiased dithered sign mechanism.
By \eqref{eq:MSEDithSignMech} and the fact that $\int_{-1}^{1} f_\nu(s)ds=1$, we have, for any $\lambda>0$,
\begin{align}
    &\mathcal{R}(Q_{\epsilon,\nu})\\
    =& \int_{-1}^{1}\left[s^2 f_\nu(s) + \frac{(e^\epsilon+1)^2}{4(e^\epsilon-1)^2 f_\nu(s)}\right]ds - 1 \nonumber\\
    & + \lambda \left(\int_{-1}^{1} f_\nu(s)ds-1\right)\\
    = & \int_{-1}^{1}\left[(s^2+\lambda) f_\nu(s) + \frac{(e^\epsilon+1)^2}{4(e^\epsilon-1)^2 f_\nu(s)}\right]ds \nonumber \\
    & - (\lambda + 1).
\end{align}

By the arithmetic mean--geometric mean (AM--GM) inequality, we have
\begin{align}
    &\int_{-1}^{1}\left[(s^2+\lambda) f_\nu(s) + \frac{(e^\epsilon+1)^2}{4(e^\epsilon-1)^2 f_\nu(s)}\right]ds\\
    \geq & \int_{-1}^{1}2\sqrt{(s^2+\lambda) f_\nu(s) \times \frac{(e^\epsilon+1)^2}{4(e^\epsilon-1)^2 f_\nu(s)}}ds\\
    = & \frac{e^\epsilon+1}{e^\epsilon-1} \int_{-1}^{1}\sqrt{s^2+\lambda}ds\\
    = & \frac{e^\epsilon+1}{e^\epsilon-1} \left(\sqrt{1+\lambda} + \lambda \arsinh \left(\frac{1}{\sqrt{\lambda}}\right) \right).
\end{align}

Thus, for any $\lambda>0$, we have
\begin{multline}
    \mathcal{R}(Q_{\epsilon,\nu}) \geq \\\frac{e^\epsilon+1}{e^\epsilon-1} \left(\sqrt{1+\lambda} + \lambda \arsinh \left(\frac{1}{\sqrt{\lambda}}\right) \right)
    - (\lambda+1). \label{eq:dithSignMSELBByAMGM}
\end{multline}

By the equality condition for the AM--GM inequality, \eqref{eq:dithSignMSELBByAMGM} holds with equality if and only if $(s^2+\lambda)f_\nu(s)=\frac{(e^\epsilon+1)^2}{4(e^\epsilon-1)^2f_\nu(s)}$
for almost every $s \in (-1,1)$, or equivalently,
\begin{align}
    f_\nu(s)
    = \frac{e^\epsilon+1}{2(e^\epsilon-1)\sqrt{s^2+\lambda}}
\end{align}
for almost every $s \in (-1,1)$.
In particular, setting $\lambda=\lambda_\epsilon$ as defined in \eqref{eq:defLambda}, we obtain
\begin{align}
    \mathcal{R}(Q_{\epsilon,\nu}) \geq \frac{e^\epsilon+1}{e^\epsilon-1} \coth\left(\frac{e^\epsilon-1}{e^\epsilon+1}\right)-1,
\end{align}
with equality if and only if $\nu=\nu_\epsilon^*$.
This completes the proof of Proposition~\ref{prop:optimizedDithSign}.

\section{Proofs of Propositions in Section~\ref{sec:converse}}
We introduce some additional notation.
For $t \in \mathbb{R}$, let $[t]_+:=\max\{t,0\}$ and $[t]_-:=\max\{-t,0\}$.
Also, for $\epsilon>0$ and $t \in \mathbb{R}$, let
\begin{align}
    \sigma_\epsilon(t)
    := \min\{t,e^\epsilon t\}
    = \begin{cases}
        t & (\text{if }t \geq 0)\\
        e^\epsilon t & (\text{if }t < 0)
    \end{cases}.
\end{align}
We observe that $\sigma_\epsilon$ is strictly increasing, concave, and positively homogeneous of degree $1$.
In particular, its concavity and positive homogeneity imply that $\sigma_\epsilon$ is superlinear.
Also, for $\pi \in \mathcal{P}(\mathcal{X})$ and $Q \in  \mathcal{P}(\mathcal{X}\rightarrow \mathbb{R})$, let $\pi\cdot Q \in \mathcal{P}(\mathcal{X}\times \mathbb{R})$ denote their semi-direct product, i.e., the joint distribution of $(X,Z)$ when $X\sim \pi$ and $Z \sim Q(\cdot|X)$.

\subsection{Proof of Proposition~\ref{prop:weakDual}}
Let us fix $\pi \in \mathcal{P}(\mathcal{X})$ and $Q \in \mathcal{P}_\epsilon^\UB$.
We need to show that
\begin{align}
    \mathcal{R}(Q;\pi) \geq \tilde{\mathcal{M}}(\epsilon;\pi). \label{eq:weakDualFixedQ}
\end{align}
If $\mathcal{R}(Q;\pi)=\infty$, then \eqref{eq:weakDualFixedQ} holds trivially.
Henceforth, we assume $\mathcal{R}(Q;\pi)<\infty$.

First, since the first marginal of $\pi\cdot Q$ is $\pi$, for any bounded measurable function
$\varphi:\mathcal{X}\rightarrow\mathbb{R}$, we have
\begin{align}
    \int \varphi(x)d(\pi\cdot Q)(x,z) = \int \varphi(x) d\pi(x). \label{eq:primalMarginalXCond}
\end{align}

Next, since $Q$ is unbiased, $\mathbb{E}_{\pi,Q}[Z|X]=X$ almost surely.
Equivalently, for any bounded measurable function $\psi:\mathcal{X}\rightarrow\mathbb{R}$, we have
\begin{align}
    \int z\psi(x)d(\pi\cdot Q)(x,z) = \int x\psi(x)d\pi(x). \label{eq:primalUBCond}
\end{align}

Finally, since $Q$ satisfies $\epsilon$-LDP, for every $x,x'\in\mathcal{X}$ and every non-negative measurable function $v:\mathbb{R}\rightarrow\mathbb{R}_+$, we have
\begin{align}
    \mathbb{E}_{Q} [v(Z)|X=x] \leq e^\epsilon \mathbb{E}_{Q} [v(Z)|X=x'].
\end{align}
Applying this inequality with $v(z)=u(x,x',z)$ and integrating both sides with respect to $\pi\times\pi$, we obtain, for any non-negative measurable function $u:\mathcal{X}^2\times\mathbb{R}\rightarrow\mathbb{R}_+$,
\begin{align}
    &\iint \mathbb{E}_{Q} [u(x,x',Z)|X=x] d\pi(x)d\pi(x') \\
    \leq &e^\epsilon \iint \mathbb{E}_{Q} [u(x,x',Z)|X=x'] d\pi(x)d\pi(x'),
\end{align}
or equivalently,
\begin{align}
    & \iint u(x,x',z) d(\pi\cdot Q)(x,z)d\pi(x') \label{eq:LDPDualConst1}\\
    \leq & e^\epsilon \iint u(x,x',z) d(\pi\cdot Q)(x',z)d\pi(x) \label{eq:LDPDualConstIneq}\\
    = & e^\epsilon \iint u(x',x,z) d(\pi\cdot Q)(x,z)d\pi(x'). \label{eq:LDPDualConst2}
\end{align}

Motivated by these observations, we define the Lagrangian for bounded measurable functions $\varphi,\psi:\mathcal{X} \rightarrow \mathbb{R}$ and a non-negative measurable function $u:\mathcal{X}^2 \times \mathbb{R} \rightarrow \mathbb{R}_+$ for which the integrals in \eqref{eq:LDPDualConst1} and \eqref{eq:LDPDualConst2} are finite:
\begin{align}
    &\mathcal{L}_{\epsilon;\pi}(Q,\varphi,\psi,u) \\
    :=& \int (z-x)^2 d(\pi\cdot Q)(x,z) \nonumber \\
    & + \left(\int \varphi(x) d\pi(x)-\int \varphi(x)d(\pi\cdot Q)(x,z) \right) \nonumber\\
    & +\left(\int x\psi(x)d\pi(x) - \int z\psi(x)d(\pi\cdot Q)(x,z)\right) \nonumber\\
    & +\iint u(x,x',z) d(\pi\cdot Q)(x,z)d\pi(x') \nonumber \\
    & - e^\epsilon \iint u(x',x,z) d(\pi\cdot Q)(x,z)d\pi(x').
\end{align}
It follows from the above observations that $\mathcal{R}(Q;\pi) \geq \mathcal{L}_{\epsilon;\pi}(Q,\varphi,\psi,u)$.
Recalling the definition of $\xi_{\varphi,\psi}$, we can rewrite the Lagrangian as
\begin{align}
    &\mathcal{L}_{\epsilon;\pi}(Q,\varphi,\psi,u) \\
    =& \int (\varphi(x)+x\psi(x))d\pi(x) \nonumber\\
     & +\int \xi_{\varphi,\psi}(x,z)d(\pi\cdot Q)(x,z) \nonumber\\
     & -\iint (e^\epsilon u(x',x,z)-u(x,x',z))d\pi(x') d(\pi\cdot Q)(x,z). \label{eq:lagrangianAltForm}
\end{align}

Thus, if $(\varphi,\psi,u)$ satisfies
\begin{align}
    \xi_{\varphi,\psi}(x,z) \geq \int(e^\epsilon u(x',x,z)-u(x,x',z))d\pi(x') \label{eq:dualFeasInitialCond}
\end{align}
for \emph{all} $z \in \mathbb{R}$ and $\pi$-almost every $x$, we have\footnote{
    In more detail, if $Q$ satisfies $\epsilon$-LDP, then $\pi\cdot Q$ is absolutely continuous with respect to $\pi\times Q(\cdot|x_0)$ for any fixed $x_0\in\mathcal{X}$.
    Thus, by Fubini's theorem, if \eqref{eq:dualFeasInitialCond} holds for all $z \in \mathbb{R}$ and $\pi$-almost every $x$, then it holds for $(\pi\cdot Q)$-almost every $(x,z)$.
    \label{footnote:jointACwrtProd}
}
\begin{align}
    \mathcal{L}_{\epsilon;\pi}(Q,\varphi,\psi,u) \geq \int (\varphi(x)+x\psi(x))d\pi(x). \label{eq:dualIneqWithLag}
\end{align}
To eliminate $u$ from \eqref{eq:dualFeasInitialCond}, we present the following lemma.

\begin{lemma}\label{lem:dualFeasEquivCond}
    Let $(\mathcal{X},\mathcal{F},\pi)$ be a finite measure space, and let $\epsilon>0$ be given.
    For any bounded measurable function $\xi:\mathcal{X}\rightarrow\mathbb{R}$, the following are equivalent:
    \begin{enumerate}
        \item[(i)] $\int \sigma_\epsilon(\xi(x))d\pi(x) \geq 0$.
        \item[(ii)] There exists a bounded non-negative measurable function $u:\mathcal{X}^2\rightarrow\mathbb{R}$ such that
        \begin{align}
            \xi(x) \geq \int (e^\epsilon u(x',x)-u(x,x'))d\pi(x') \label{eq:dualFeasEquivCond}
        \end{align}
        for $\pi$-almost every $x$.
    \end{enumerate}
\end{lemma}

\begin{IEEEproof}[Proof of Lemma~\ref{lem:dualFeasEquivCond}]
    \begin{itemize}
        \item (ii)$\rightarrow$(i):       
            By (ii), the monotonicity and superlinearity of $\sigma_\epsilon$, and the nonnegativity of $u$, we have, for $\pi$-almost every $x$,
            \begin{align}
                &\sigma_\epsilon(\xi(x)) \\
                \geq &\sigma_\epsilon\left(e^\epsilon \int u(x',x)d\pi(x')-\int u(x,x')d\pi(x')\right)\\
                \geq & e^\epsilon \sigma_\epsilon\left(\int u(x',x)d\pi(x')\right) \nonumber\\
                & + \sigma_\epsilon\left(-\int u(x,x')d\pi(x')\right)\\
                = & e^\epsilon \int u(x',x)d\pi(x') - e^\epsilon \int u(x,x')d\pi(x')\\
                = & e^\epsilon \int (u(x',x)-u(x,x'))d\pi(x').
            \end{align}
            
            Hence, we have
            \begin{align}
                &\int \sigma_\epsilon(\xi(x))d\pi(x) \\
                \geq & e^\epsilon \iint (u(x',x)-u(x,x'))d\pi(x')d\pi(x)\\
                = & 0,
            \end{align}
            where the last equality follows from Fubini's theorem, which applies since $\pi$ is finite and $u$ is bounded.
        \item (i)$\rightarrow$(ii):
            We seek a function $u$ such that $u(x,x')=0$ whenever $\xi(x)\geq 0$ and $u(x',x)=0$
            whenever $\xi(x)<0$.
            To this end, we consider the following choice of $u$:
            \begin{align}
                u(x,x')=\frac{1}{C}[\xi(x)]_- [\xi(x')]_+
            \end{align}
            for some constant $C> 0$ to be specified.
            With this choice, the RHS of \eqref{eq:dualFeasEquivCond} takes the following form:
            \begin{itemize}
                \item If $\xi(x) \geq 0$, then
                \begin{multline}
                    \int (e^\epsilon u(x',x)-u(x,x'))d\pi(x') =\\ \xi(x)\cdot \frac{e^\epsilon}{C} \int [\xi(x')]_- d\pi(x').
                \end{multline}
                \item If $\xi(x)<0$, then
                \begin{multline}
                    \int (e^\epsilon u(x',x)-u(x,x'))d\pi(x') =\\ \xi(x)\cdot \frac{1}{C}\int [\xi(x')]_+ d\pi(x').
                \end{multline}
            \end{itemize}
            Now, note that (i) is equivalent to
            \begin{align}
                \int [\xi(x')]_+ d\pi(x') \geq e^\epsilon \int [\xi(x')]_- d\pi(x').
            \end{align}
            Thus, we can choose $C$ so that $u$ satisfies \eqref{eq:dualFeasEquivCond} as follows:
            \begin{enumerate}
                \item If $\int [\xi(x')]_+ d\pi(x')=0$, then (i) implies that $\xi(x)=0$ for $\pi$-almost every $x$.
                Thus, \eqref{eq:dualFeasEquivCond} holds with equality for any choice of $C > 0$.
                In this case, $u(x,x') = 0$ for $(\pi \times \pi)$-almost every $(x,x')$.
                \item If $\int [\xi(x')]_+ d\pi(x')>0$, then setting
                \begin{align}
                    C=\int [\xi(x')]_+ d\pi(x')
                \end{align}
                satisfies \eqref{eq:dualFeasEquivCond}, with equality whenever $\xi(x)<0$.
            \end{enumerate}
    \end{itemize}
\end{IEEEproof}

Now, let $(\varphi,\psi)\in\mathcal{D}_{\epsilon,\pi}$ be arbitrary.
Recall that, by definition,
\begin{align}
    \int \sigma_\epsilon(\xi_{\varphi,\psi}(x,z))d\pi(x)
    \geq 0,\quad \forall z\in\mathbb{R}.
\end{align}

Thus, for each $z\in\mathbb{R}$, the function $\xi_{\varphi,\psi}(\cdot,z)$ satisfies condition (i) of Lemma~\ref{lem:dualFeasEquivCond}.
Following the construction in the proof of Lemma~\ref{lem:dualFeasEquivCond}, we define
$u_{\varphi,\psi}:\mathcal{X}^2\times\mathbb{R} \rightarrow\mathbb{R}_+$ as follows.
\begin{itemize}
    \item For each $z \in \mathbb{R}$, let
    \begin{align}
        C_{\varphi,\psi}(z) = \int [\xi_{\varphi,\psi}(x'',z)]_+ d\pi(x'').
    \end{align}
    \item If $C_{\varphi,\psi}(z)=0$, we set $u_{\varphi,\psi}(x,x',z)=0$ for all $(x,x') \in \mathcal{X}^2$.
    \item If $C_{\varphi,\psi}(z)>0$, we set
    \begin{align}
        u_{\varphi,\psi}(x,x',z) = \frac{[\xi_{\varphi,\psi}(x,z)]_- [\xi_{\varphi,\psi}(x',z)]_+}{C_{\varphi,\psi}(z)}.
    \end{align}
\end{itemize}

By construction, $u_{\varphi,\psi}$ is jointly measurable and satisfies \eqref{eq:dualFeasInitialCond} for every $z\in\mathbb{R}$ and $\pi$-almost every $x$.
Furthermore, we can verify that the integrals in \eqref{eq:LDPDualConst1} and \eqref{eq:LDPDualConst2} are finite for $u=u_{\varphi,\psi}$ as follows:
\begin{itemize}
    \item For each $(x,z) \in \mathcal{X} \times \mathbb{R}$ such that $C_{\varphi,\psi}(z)>0$, we have
    \begin{align}
        \int u_{\varphi,\psi}(x,x',z)d\pi(x') = [\xi_{\varphi,\psi}(x,z)]_- \label{eq:tempDualInt1}
    \end{align}
    and
    \begin{align}
        &\int u_{\varphi,\psi}(x',x,z)d\pi(x') \\
        = &\frac{\int [\xi_{\varphi,\psi}(x',z)]_-d\pi(x')}{C_{\varphi,\psi}(z)} [\xi_{\varphi,\psi}(x,z)]_+ \label{eq:tempDualInt3}\\
        \leq & e^{-\epsilon} [\xi_{\varphi,\psi}(x,z)]_+. \label{eq:tempDualInt2}
    \end{align}

    If $C_{\varphi,\psi}(z)=0$, both integrals vanish.

    \item Since $\mathcal{R}(Q;\pi)<\infty$ and $\mathcal{X}$ is bounded, both $(z-x)^2$ and $|z|$ are integrable with respect to $\pi\cdot Q$.
    Together with the boundedness of $\varphi$ and $\psi$, this implies that $\xi_{\varphi,\psi}(x,z)=(z-x)^2-\varphi(x)-z\psi(x)$ is also integrable with respect to $\pi\cdot Q$.
    
    \item Hence, by \eqref{eq:tempDualInt1} and \eqref{eq:tempDualInt2}, the integrals in \eqref{eq:LDPDualConst1} and \eqref{eq:LDPDualConst2} are finite.
\end{itemize}

Thus, by \eqref{eq:dualIneqWithLag}, we have
\begin{align}
    \mathcal{R}(Q;\pi)
    &\geq \mathcal{L}_{\epsilon;\pi}
    (Q,\varphi,\psi,u_{\varphi,\psi})\label{eq:weakDualChain1}
    \\
    &\geq \int (\varphi(x)+x\psi(x))d\pi(x).
    \label{eq:weakDualChain2}
\end{align}

Taking the supremum over $(\varphi,\psi)\in\mathcal{D}_{\epsilon,\pi}$ yields \eqref{eq:weakDualFixedQ}, which completes the proof of Proposition~\ref{prop:weakDual}.

\subsection{Proof of Proposition~\ref{prop:compSlackness}}
We first note that the boundedness of $\varphi$ and $\psi$ implies that $\xi_{\varphi,\psi}(x,z)>0$ for all $x\in\mathcal{X}$ whenever $|z|$ is sufficiently large.
Thus, \texttt{(CS2)} implies that $Z$ is almost surely bounded, and hence $\mathcal{R}(Q;\pi)<\infty$.

To establish \eqref{eq:strongDuality}, it suffices to show that equality holds in both \eqref{eq:weakDualChain1} and \eqref{eq:weakDualChain2}, that is,
\begin{align}
    \mathcal{L}_{\epsilon;\pi}(Q,\varphi,\psi,u_{\varphi,\psi}) &= \mathcal{R}(Q;\pi), \label{eq:strongDualityPrimalEqual}\\
    \mathcal{L}_{\epsilon;\pi}(Q,\varphi,\psi,u_{\varphi,\psi}) &= \int (\varphi(x)+x\psi(x))d\pi(x). \label{eq:strongDualityDualEqual}
\end{align}

\subsubsection{Proof of (\ref{eq:strongDualityPrimalEqual})}

From \eqref{eq:primalMarginalXCond}, \eqref{eq:primalUBCond}, and \eqref{eq:LDPDualConstIneq}, we observe that \eqref{eq:strongDualityPrimalEqual} holds if and only if \eqref{eq:LDPDualConstIneq} becomes an equality, that is,
\begin{multline}
    \iint u_{\varphi,\psi}(x,x',z) d(\pi\cdot Q)(x,z)d\pi(x') =\\ e^\epsilon \iint u_{\varphi,\psi}(x',x,z) d(\pi\cdot Q)(x,z)d\pi(x').
\end{multline}

We can rewrite the above equality as
\begin{align}
    &\iiint u_{\varphi,\psi}(x,x',z) Q(dz|x) d\pi(x)d\pi(x') \\
    = &e^\epsilon \iiint u_{\varphi,\psi}(x,x',z) Q(dz|x') d\pi(x)d\pi(x').
\end{align}

Since $Q$ satisfies $\epsilon$-LDP, $e^\epsilon Q(\cdot|x')-Q(\cdot|x)$ is a non-negative measure for every $(x,x') \in \mathcal{X}^2$.
As $u_{\varphi,\psi}$ is non-negative, it follows that \eqref{eq:strongDualityPrimalEqual} holds if and only if, for $(\pi \times \pi)$-almost every $(x,x')$, we have $u_{\varphi,\psi}(x,x',z)=0$ for $(e^\epsilon Q(\cdot|x')-Q(\cdot|x))$-almost every $z$.
Now, by construction, $u_{\varphi,\psi}(x,x',z) > 0$ only if $\xi_{\varphi,\psi}(x,z)<0$ and $\xi_{\varphi,\psi}(x',z)>0$, or equivalently, $z \in H_{x}^{\varphi,\psi} \cap L_{x'}^{\varphi,\psi}$.
Thus, \texttt{(CS1)} implies \eqref{eq:strongDualityPrimalEqual}.

\subsubsection{Proof of (\ref{eq:strongDualityDualEqual})}
From \eqref{eq:lagrangianAltForm} and \eqref{eq:dualFeasInitialCond}, we observe that \eqref{eq:strongDualityDualEqual} holds if and only if
\begin{multline}
    \xi_{\varphi,\psi}(x,z) =\\
    \int(e^\epsilon u_{\varphi,\psi}(x',x,z)-u_{\varphi,\psi}(x,x',z))d\pi(x') \label{eq:strongDualityDualEqualEquivCond}
\end{multline}
for $(\pi\cdot Q)$-almost every $(x,z)$.

If $\int [\xi_{\varphi,\psi}(x',z)]_+d\pi(x')=0$, then both sides of \eqref{eq:strongDualityDualEqualEquivCond} are zero for $\pi$-almost every $x$.
Otherwise, from \eqref{eq:tempDualInt1} and \eqref{eq:tempDualInt3}, we have
\begin{align}
    & \int (e^\epsilon u_{\varphi,\psi}(x',x,z) - u_{\varphi,\psi}(x,x',z))d\pi(x')\\
    = &    e^\epsilon \frac{\int [\xi_{\varphi,\psi}(x',z)]_-d\pi(x')}{\int [\xi_{\varphi,\psi}(x',z)]_+d\pi(x')} [\xi_{\varphi,\psi}(x,z)]_+ - [\xi_{\varphi,\psi}(x,z)]_-.
\end{align}

In this case, since
\begin{align}
    \xi_{\varphi,\psi}(x,z)=[\xi_{\varphi,\psi}(x,z)]_+-[\xi_{\varphi,\psi}(x,z)]_-,
\end{align}
it follows that \eqref{eq:strongDualityDualEqualEquivCond} holds if 
\begin{align}
     e^\epsilon {\int [\xi_{\varphi,\psi}(x',z)]_-d\pi(x')} = {\int [\xi_{\varphi,\psi}(x',z)]_+d\pi(x')},
\end{align}
or equivalently,
\begin{align}
    \int \sigma_\epsilon(\xi_{\varphi,\psi}(x',z)) d\pi(x')=0. \label{eq:CompSlackDualTemp}
\end{align}

Now, \texttt{(CS2)} implies that for any fixed $x_0 \in \mathcal{X}$, \eqref{eq:CompSlackDualTemp} holds for $Q(\cdot|x_0)$-almost every $z$.
It follows that \eqref{eq:strongDualityDualEqualEquivCond} holds for $\pi$-almost every $x \in \mathcal{X}$ and $Q(\cdot|x_0)$-almost every $z$.
Since $\pi\cdot Q$ is absolutely continuous with respect to $\pi\times Q(\cdot|x_0)$ as noted in Footnote~\ref{footnote:jointACwrtProd}, we conclude that \eqref{eq:strongDualityDualEqualEquivCond} holds for $(\pi\cdot Q)$-almost every $(x,z)$, and thus \eqref{eq:strongDualityDualEqual} holds.

\subsection{Proof of Proposition~\ref{prop:dualVarRepr}}
For simplicity, let us write 
$\xi^*_\epsilon=\xi_{\varphi^*_\epsilon,\psi^*_\epsilon}$.
Note that
\begin{multline}
    \xi_\epsilon^* (x,z) =\\ \begin{cases}
        z^2 - 2xz-\lambda_\epsilon & (\text{if }x \in (-1,1))\\
        z^2 - \frac{2\lambda_\epsilon \kappa_\epsilon x}{1-\kappa_\epsilon}z + \lambda_\epsilon \frac{1+\kappa_\epsilon}{1-\kappa_\epsilon} & (\text{if }x \in \{1,-1\})
    \end{cases}.
\end{multline}

Also, we note the following properties of $(\lambda_\epsilon,\kappa_\epsilon)$.
\begin{itemize}
    \item By the identity $1+\csch^2(\theta)=\coth^2(\theta)$, we have
        \begin{align}
            1+\lambda_\epsilon = \left(\frac{e^\epsilon+1}{e^\epsilon-1}\right)^2 \frac{1}{\kappa_\epsilon^2}. \label{eq:lambdaKappaRelation}
        \end{align}
    \item Recall that $(e^{\epsilon_0}+1) \tanh\left(\frac{e^{\epsilon_0}-1}{e^{\epsilon_0}+1}\right) = 1$, and observe that $t \mapsto (t+1)\tanh\left(\frac{t-1}{t+1}\right)$ is monotone increasing in $t \geq 1$.
    Hence, as $\epsilon \leq \epsilon_0$, we have
    \begin{align}
        (e^\epsilon+1) \tanh\left(\frac{e^{\epsilon}-1}{e^{\epsilon}+1}\right) \leq 1.
    \end{align}
    Consequently, we have
    \begin{align}
        \kappa_\epsilon \leq \frac{1}{e^\epsilon - 1}. \label{eq:kappaBoundHighPriv}
    \end{align}
    From \eqref{eq:lambdaKappaRelation}, we also obtain
    \begin{align}
        1+\lambda_\epsilon \geq (e^\epsilon+1)^2. \label{eq:lambdaBoundHighPriv}
    \end{align}
\end{itemize}

We also introduce some additional notation.
Let us define $z_\epsilon^+,z_\epsilon^-:\mathbb{R} \rightarrow \mathbb{R}$ as
\begin{align}
    z_\epsilon^+(s) &=  s+\sqrt{s^2+\lambda_\epsilon},\\
    z_\epsilon^-(s) &=  s-\sqrt{s^2+\lambda_\epsilon}.
\end{align}

Note that both $z_\epsilon^+$ and $z_\epsilon^-$ are continuous and strictly increasing, with $z_\epsilon^+(s)>0$ and $z_\epsilon^-(s)<0$ for all $s \in \mathbb{R}$.
Also, the following function
\begin{align}
    s_\epsilon(z) := \frac{z^2-\lambda_\epsilon}{2z}, \quad z \in \mathbb{R} \backslash \{0\},
\end{align}
is a left inverse of both $z_\epsilon^+$ and $z_\epsilon^-$, that is, $s_\epsilon(z_\epsilon^+(s))=s_\epsilon(z_\epsilon^-(s))=s$.
Furthermore, from the construction of $Q_\epsilon^*$, its output has values in
\begin{align}
    \mathcal{Z}_\epsilon := (z_\epsilon^-(-1),z_\epsilon^-(1)) \cup (z_\epsilon^+(-1),z_\epsilon^+(1)).
\end{align}

Thus, by letting
\begin{align}
    H_{x;\epsilon} = H_x^{\varphi_\epsilon^*,\psi_\epsilon^*} \cap \mathcal{Z}_\epsilon, \quad L_{x;\epsilon} = L_x^{\varphi_\epsilon^*,\psi_\epsilon^*} \cap \mathcal{Z}_\epsilon,
\end{align}

we can reduce the proof as follows:
\begin{itemize}
    \item To show $(\varphi_\epsilon^*,\psi_\epsilon^*) \in \mathcal{D}_{\epsilon, \pi_\epsilon^*}$ and \texttt{(CS2)}, it suffices to show that 
        \begin{align}
            \int \sigma_\epsilon(\xi_{\epsilon}^*(x,z))d\pi_\epsilon^*(x) &\geq 0, \quad \forall z \in \mathbb{R}, \label{eq:dualFeasHighPrivEquiv}\\
            \int \sigma_\epsilon(\xi_{\epsilon}^*(x,z))d\pi_\epsilon^*(x) &= 0, \quad \forall z \in \mathcal{Z}_\epsilon. \label{eq:CS2HighPrivEquiv}
    \end{align}
    \item To show \texttt{(CS1)}, it suffices to show that
    \begin{align}
        Q_\epsilon^*(H_{x;\epsilon} \cap L_{x';\epsilon}|x) = e^\epsilon Q_\epsilon^*(H_{x;\epsilon} \cap L_{x';\epsilon}|x') \label{eq:CS1HighPrivEquiv}
    \end{align}
    for all $(x,x') \in \mathcal{X}^2$.
\end{itemize}

\subsubsection{Analysis of the Sign}
To characterize $\sigma_\epsilon(\xi_{\epsilon}^*(x,z))$, $H_x^{\varphi_\epsilon^*,\psi_\epsilon^*}$, and $L_x^{\varphi_\epsilon^*,\psi_\epsilon^*}$, we first examine the sign of $\xi_{\epsilon}^*(x,z)$.

\begin{itemize}
    \item If $x \in (-1,1)$, then we can observe that
    \begin{align}
        \xi_\epsilon^*(x,z) = (z-z_\epsilon^-(x))(z-z_\epsilon^+(x)).
    \end{align}
    Hence, for a fixed $x \in (-1,1)$, we have $\xi_{\epsilon}^*(x,z)<0$ if and only if $z \in (z_\epsilon^-(x), z_\epsilon^+(x))$.

    \item If $x=1$, then we claim that
    \begin{align}
        \xi_\epsilon^*(1,z_\epsilon^+(-1))<0, \quad \xi_\epsilon^*(1,z_\epsilon^+(1))<0. \label{eq:xiAtx1Negative}
    \end{align}
    We prove \eqref{eq:xiAtx1Negative} below.
    Then, as $\xi_\epsilon^*(1,z)$ is a monic quadratic polynomial in $z$ such that $\xi_\epsilon^*(1,0)=\lambda_\epsilon \frac{1+\kappa_\epsilon}{1-\kappa_\epsilon}>0$, it follows that     
    $\xi_\epsilon^*(1,z)$ has two real roots $w_{\epsilon,1},w_{\epsilon,2}$ such that
    \begin{align}
        0<w_{\epsilon,1} < z_\epsilon^+(-1) < z_\epsilon^+(1)<w_{\epsilon,2}.
    \end{align}

    Therefore, $\xi_\epsilon^*(1,z)<0$ if and only if $z \in (w_{\epsilon,1},w_{\epsilon,2})$.
    In particular, $\xi_\epsilon^*(1,z) \geq 0$ for every $z \leq 0$ and $\xi_\epsilon^*(1,z_\epsilon^+(s))<0$ for all $s \in [-1,1]$.

    \item If $x=-1$, then as $\xi_{\epsilon}^*(-1,-z)=\xi_{\epsilon}^*(1,z)$, the following holds:
    \begin{itemize}
        \item $\xi_{\epsilon}^*(-1,z)$ has two real roots $-w_{\epsilon,1}$ and $-w_{\epsilon,2}$, so that $\xi_{\epsilon}^*(-1,z)<0$ if and only if $z \in (-w_{\epsilon,2},-w_{\epsilon,1})$.
        \item $\xi_{\epsilon}^*(-1,z_\epsilon^-(s))<0$ for all $s \in [-1,1]$.
        \item $\xi_{\epsilon}^*(-1,z) \geq 0$ for all $z \geq 0$.
    \end{itemize}
\end{itemize}

\begin{IEEEproof}[Proof of (\ref{eq:xiAtx1Negative})]
    Let us fix $s \in \{-1,1\}$, and let $z=z_\epsilon^+(s)$.
    Note that as $s^2=1$, we have
    \begin{align}
        z &= s+\sqrt{1+\lambda_\epsilon}.
    \end{align}
    Moreover, since $s_\epsilon(z_\epsilon^+(s))=s$, we have
    \begin{align}
        s = \frac{z^2-\lambda_\epsilon}{2z}, \quad \lambda_\epsilon = z^2-2sz.
    \end{align}
 
    Hence, we have
    \begin{align}
        \xi_\epsilon^*(1,z) =& z^2 - \frac{2\lambda_\epsilon \kappa_\epsilon}{1-\kappa_\epsilon}z + \lambda_\epsilon \frac{1+\kappa_\epsilon}{1-\kappa_\epsilon}\\
        = & z^2 - \frac{2\lambda_\epsilon \kappa_\epsilon}{1-\kappa_\epsilon}z +  \frac{1+\kappa_\epsilon}{1-\kappa_\epsilon}(z^2-2sz)\\
        = & \frac{2z(z-(\lambda_\epsilon \kappa_\epsilon + s(1+\kappa_\epsilon)))}{1-\kappa_\epsilon}\\
        = & \frac{2z}{1-\kappa_\epsilon} \left(z-s - \kappa_\epsilon(\lambda_\epsilon+s)\right)\\
        = & \frac{2z}{1-\kappa_\epsilon} \left(\sqrt{1+\lambda_\epsilon} - \kappa_\epsilon(\lambda_\epsilon+s)\right).
    \end{align}

    From \eqref{eq:lambdaKappaRelation}, we have 
    $\kappa_\epsilon = \frac{e^\epsilon+1}{(e^\epsilon-1)\sqrt{1+\lambda_\epsilon}}$, and hence
    \begin{align}
        &\frac{(1-\kappa_\epsilon)\sqrt{1+\lambda_\epsilon}}{2z}\xi_\epsilon^*(1,z) \\
        =& (1+\lambda_\epsilon) - \frac{e^\epsilon+1}{e^\epsilon-1}(\lambda_\epsilon+s)\\
        =& -\frac{2(1+\lambda_\epsilon)}{e^\epsilon-1} + \frac{e^\epsilon+1}{e^\epsilon-1}(1-s).
    \end{align}

    Finally, from \eqref{eq:lambdaBoundHighPriv} and $e^\epsilon \geq 1$, we have
    \begin{align}
        &\frac{(1-\kappa_\epsilon)\sqrt{1+\lambda_\epsilon}}{2z}\xi_\epsilon^*(1,z) \\
        \leq & - \frac{2(e^\epsilon+1)^2}{e^\epsilon-1}+ \frac{e^\epsilon+1}{e^\epsilon-1}(1-s)\\
        = & \frac{e^\epsilon+1}{e^\epsilon-1}\left(-2(e^\epsilon+1)+1-s\right)\\
        \leq & \frac{e^\epsilon+1}{e^\epsilon-1}\left(-3-s\right) < 0.
    \end{align}

    Thus, we conclude that $\xi_\epsilon^*(1,z)<0$ for $z = z_\epsilon^+(s)$, $s=\pm 1$.
\end{IEEEproof}

We now use these sign properties to establish that $(\varphi_\epsilon^*,\psi_\epsilon^*)
\in\mathcal{D}_{\epsilon,\pi_\epsilon^*}$ and to verify \texttt{(CS1)}--\texttt{(CS2)}.

\subsubsection{Proof of Dual Feasibility and \texttt{(CS2)}}
Since $\pi_\epsilon^*$ is reflection-symmetric and $\xi_{\epsilon}^*(-x,-z)=\xi_{\epsilon}^*(x,z)$, we have
\begin{align}
    \int \sigma_\epsilon(\xi_{\epsilon}^*(x,-z))d\pi_\epsilon^*(x) &= \int \sigma_\epsilon(\xi_{\epsilon}^*(-x,-z))d\pi_\epsilon^*(x)\\
    & = \int \sigma_\epsilon(\xi_{\epsilon}^*(x,z))d\pi_\epsilon^*(x).
\end{align}
Thus, as $z_\epsilon^-(-s)=-z_\epsilon^+(s)$, it suffices to show that 
\begin{align}
    \int \sigma_\epsilon(\xi_{\epsilon}^*(x,z))d\pi_\epsilon^*(x) &\geq 0, \quad \forall z \geq 0, \label{eq:dualFeasHighPrivPositiveOnly}\\
    \int \sigma_\epsilon(\xi_{\epsilon}^*(x,z))d\pi_\epsilon^*(x) &= 0, \quad \forall z \in (z_\epsilon^+(-1),z_\epsilon^+(1)). \label{eq:CS2HighPrivPositiveOnly}
\end{align}

Next, we present some useful integral identities involving the interior density $g_\epsilon$ of $\pi_\epsilon^*$.
Recall that
\begin{align}
    g_\epsilon(x) = \frac{\lambda_\epsilon (e^\epsilon+1)}{2(e^\epsilon-1)(x^2+\lambda_\epsilon)^{3/2}}, \quad x \in (-1,1).
\end{align}
\begin{itemize}
    \item As in \eqref{eq:defKappa}, we have $\kappa_\epsilon = \int_{-1}^{1}g_\epsilon(x)dx$.
    \item As $g_\epsilon$ is an even function, we have $\int_{-1}^{1}xg_\epsilon(x)dx=0$.
    \item The indefinite integrals of $g_\epsilon(x)$ and $xg_\epsilon(x)$ are
    \begin{align}
        \int g_\epsilon(x) dx &= \frac{(e^\epsilon+1)x}{2(e^\epsilon-1)\sqrt{x^2+\lambda_\epsilon}}+C,\\
        \int xg_\epsilon(x) dx &= -\frac{\lambda_\epsilon(e^\epsilon+1)}{2(e^\epsilon-1)\sqrt{x^2+\lambda_\epsilon}}+C.
    \end{align}
\end{itemize}

Using these, we prove \eqref{eq:dualFeasHighPrivPositiveOnly}--\eqref{eq:CS2HighPrivPositiveOnly} in a case-by-case manner.

\begin{itemize}
    \item \textbf{Case 1: } $0 \leq z \leq w_{\epsilon,1}$.
    
    In this case, we have
    \begin{align}
        \xi_{\epsilon}^*(x,z) \begin{cases}
            \geq 0 & (\text{if }x \in \{1,-1\})\\
            <  0 & (\text{if }x \in (-1,1))
        \end{cases}.
    \end{align}
    Hence, we have
    \begin{align}
        &\int \sigma_\epsilon(\xi_{\epsilon}^*(x,z))d\pi_\epsilon^*(x)\\
        = & \frac{1-\kappa_\epsilon}{2} (\xi_\epsilon^*(1,z)+\xi_\epsilon^*(-1,z)) \nonumber\\
        & + e^\epsilon \int_{-1}^{1} \xi_{\epsilon}^*(x,z) g_\epsilon(x)dx\\
        = & (1-\kappa_\epsilon)\left(z^2+\lambda_\epsilon \frac{1+\kappa_\epsilon}{1-\kappa_\epsilon}\right) 
         + e^\epsilon (z^2-\lambda_\epsilon) \kappa_\epsilon\\
        = & ((e^\epsilon-1)\kappa_\epsilon+1)z^2 + \lambda_\epsilon(1-(e^\epsilon-1)\kappa_\epsilon).
    \end{align}
    From \eqref{eq:kappaBoundHighPriv}, we have $1-(e^\epsilon-1)\kappa_\epsilon \geq 0$.
    Thus, we obtain $\int \sigma_\epsilon(\xi_{\epsilon}^*(x,z))d\pi_\epsilon^*(x) \geq 0$.

    \item \textbf{Case 2: } $w_{\epsilon,1}<z < w_{\epsilon,2}$.

    In this case, $\xi_\epsilon^*(1,z)<0$, $\xi_\epsilon^*(-1,z)>0$, and for $x \in (-1,1)$, we have
    \begin{align}
        \xi_{\epsilon}^*(x,z) \begin{cases}
            \geq 0 & (\text{if } -1<x \leq s_0)\\
            <  0 & (\text{if } s_0<x<1)
        \end{cases},
    \end{align}
    where
    \begin{align}
        s_0 = \begin{cases}
            -1 & (\text{if } z \leq z_\epsilon^+(-1))\\
            s_\epsilon(z) & (\text{if } z_\epsilon^+(-1)<z<z_\epsilon^+(1)) \\
            1 & (\text{if } z \geq z_\epsilon^+(1))
        \end{cases}.
    \end{align}

    Hence, we have
    \begin{align}
        &\int \sigma_\epsilon(\xi_{\epsilon}^*(x,z))d\pi_\epsilon^*(x)\\
        = & \frac{1-\kappa_\epsilon}{2} (e^\epsilon\xi_\epsilon^*(1,z)+\xi_\epsilon^*(-1,z)) \nonumber\\
        & + \int_{-1}^{s_0} \xi_{\epsilon}^*(x,z) g_\epsilon(x)dx\nonumber\\
        & + e^\epsilon \int_{s_0}^{1} \xi_{\epsilon}^*(x,z) g_\epsilon(x)dx\\
        = & \frac{1-\kappa_\epsilon}{2} (e^\epsilon\xi_\epsilon^*(1,z)+\xi_\epsilon^*(-1,z)) \nonumber\\
        & + \int_{-1}^{1} \xi_{\epsilon}^*(x,z) g_\epsilon(x)dx\nonumber\\
        & + (e^\epsilon-1) \int_{s_0}^{1} \xi_{\epsilon}^*(x,z) g_\epsilon(x)dx\\
        = & \frac{1-\kappa_\epsilon}{2} (e^\epsilon+1)\left(z^2+\lambda_\epsilon \frac{1+\kappa_\epsilon}{1-\kappa_\epsilon}\right) \nonumber\\
        & - (e^\epsilon-1)\lambda_\epsilon \kappa_\epsilon z + (z^2-\lambda_\epsilon)\kappa_\epsilon\nonumber\\
        & + \left[\frac{e^\epsilon+1}{2} \frac{(z^2-\lambda_\epsilon)x +2\lambda_\epsilon z}{\sqrt{x^2+\lambda_\epsilon}}\right]_{x=s_0}^{1}.
    \end{align}
    From \eqref{eq:lambdaKappaRelation}, we have $\frac{1}{\sqrt{1+\lambda_\epsilon}} = \frac{e^\epsilon-1}{e^\epsilon+1}\kappa_\epsilon$.
    Also, we have $z^2+\lambda_\epsilon \frac{1+\kappa_\epsilon}{1-\kappa_\epsilon} = (z^2-\lambda_\epsilon) + \frac{2\lambda_\epsilon}{1-\kappa_\epsilon}$.
    Hence,
    \pagebreak
    
    \begin{align}
        &\int \sigma_\epsilon(\xi_{\epsilon}^*(x,z))d\pi_\epsilon^*(x)\\
        = & \frac{1-\kappa_\epsilon}{2} (e^\epsilon+1)\left(z^2+\lambda_\epsilon \frac{1+\kappa_\epsilon}{1-\kappa_\epsilon}\right) \nonumber\\
        & - (e^\epsilon-1)\lambda_\epsilon \kappa_\epsilon z + (z^2-\lambda_\epsilon)\kappa_\epsilon\nonumber\\
        & + \frac{(e^\epsilon-1)\kappa_\epsilon}{2}(z^2-\lambda_\epsilon + 2\lambda_\epsilon z) \nonumber\\
        & - \frac{e^\epsilon+1}{2} \frac{(z^2-\lambda_\epsilon)s_0 +2\lambda_\epsilon z}{\sqrt{s_0^2+\lambda_\epsilon}}\\
        = & \frac{1-\kappa_\epsilon}{2} (e^\epsilon+1)\left(z^2+\lambda_\epsilon \frac{1+\kappa_\epsilon}{1-\kappa_\epsilon}\right) \nonumber\\
        & + \frac{(e^\epsilon+1)\kappa_\epsilon}{2}(z^2-\lambda_\epsilon) \nonumber\\
        & - \frac{e^\epsilon+1}{2} \frac{(z^2-\lambda_\epsilon)s_0 +2\lambda_\epsilon z}{\sqrt{s_0^2+\lambda_\epsilon}}\\
        = & \frac{e^\epsilon+1}{2}(z^2+\lambda_\epsilon) \nonumber \\
        & - \frac{e^\epsilon+1}{2} \frac{(z^2-\lambda_\epsilon)s_0 +2\lambda_\epsilon z}{\sqrt{s_0^2+\lambda_\epsilon}}\\
        = & \frac{e^\epsilon+1}{2\sqrt{s_0^2+\lambda_\epsilon}} \nonumber\\
         & \times \left(-z_\epsilon^-(s_0)z^2 -2\lambda_\epsilon z + \lambda_\epsilon z_\epsilon^+(s_0)\right).
    \end{align}
 
    Since $z_\epsilon^-(s_0) z_\epsilon^+(s_0)=-\lambda_\epsilon$, we have
    \begin{align}
        &\frac{2\sqrt{s_0^2+\lambda_\epsilon}}{(e^\epsilon+1)(-z_\epsilon^-(s_0))}\int \sigma_\epsilon(\xi_{\epsilon}^*(x,z))d\pi_\epsilon^*(x)\\
        = & z^2 - 2z_\epsilon^+(s_0) z + (z_\epsilon^+(s_0))^2 \\
        = & (z-z_\epsilon^+(s_0))^2.
    \end{align}

    Thus, we obtain $\int \sigma_\epsilon(\xi_{\epsilon}^*(x,z))d\pi_\epsilon^*(x) \geq 0$.
    Furthermore, if $z_\epsilon^+(-1)<z<z_\epsilon^+(1)$, then $z_\epsilon^+(s_0)=z_\epsilon^+(s_\epsilon(z))=z$, and hence $\int \sigma_\epsilon(\xi_\epsilon^*(x,z)) d\pi_\epsilon^*(x)=0$.

    \item \textbf{Case 3:} $z \geq w_{\epsilon,2}$.

    In this case, $\xi_{\epsilon}^*(x,z) \geq 0$ for all $x \in \mathcal{X}$, and hence it is trivial that $\int \sigma_\epsilon(\xi_{\epsilon}^*(x,z))d\pi_\epsilon^*(x) \geq 0$.
\end{itemize}

Thus, we conclude that $(\varphi_\epsilon^*,\psi_\epsilon^*)
\in\mathcal{D}_{\epsilon,\pi_\epsilon^*}$ and \texttt{(CS2)} holds.

\subsubsection{Proof of \texttt{(CS1)}}
By the sign properties of $\xi_\epsilon^*$ and the monotonicity of $z_\epsilon^+$ and $z_\epsilon^-$, for every $x\in\mathcal{X}$, we have
\begin{align}
    H_{x;\epsilon} &= (z_\epsilon^-(x), z_\epsilon^-(1)) \cup (z_\epsilon^+(-1), z_\epsilon^+(x)),\\
    L_{x;\epsilon} &= (z_\epsilon^-(-1), z_\epsilon^-(x)) \cup (z_\epsilon^+(x), z_\epsilon^+(1)).
\end{align}
Hence, for any $(x,x') \in \mathcal{X}^2$, we have
\begin{align}
    H_{x;\epsilon} \cap L_{x';\epsilon} = \begin{cases}
        \emptyset & (\text{if } x=x')\\
        (z_\epsilon^-(x),z_\epsilon^-(x')) & (\text{if } x<x')\\
        (z_\epsilon^+(x'), z_\epsilon^+(x)) & (\text{if } x>x')
    \end{cases}.
\end{align}

We verify \eqref{eq:CS1HighPrivEquiv} in each of the three cases as follows.

\begin{itemize}
    \item If $x=x'$, then \eqref{eq:CS1HighPrivEquiv} trivially holds.
    \item If $x<x'$, then given $X$, let $S$, $Y$, and $Z$ be generated under $Q_{\epsilon}^*(\cdot|X)$ as in Definition~\ref{def:dithSignMech}.
        Then, we have
        \begin{align}
            &Q_\epsilon^*(H_{x;\epsilon} \cap L_{x';\epsilon}|x) \\
            = &\Pr[S\in (x,x'), Y=-1|X=x] \\
            = &\frac{e^\epsilon}{e^\epsilon+1}\Pr[S\in (x,x')],
        \end{align}
        and
        \begin{align}
            &Q_\epsilon^*(H_{x;\epsilon} \cap L_{x';\epsilon}|x') \\
            = &\Pr[S\in (x,x'), Y=-1|X=x'] \\
            = &\frac{1}{e^\epsilon+1}\Pr[S\in (x,x')].
        \end{align}
        Hence \eqref{eq:CS1HighPrivEquiv} holds.
    \item Similarly, if $x>x'$, then
        
        \begin{align}
            &Q_\epsilon^*(H_{x;\epsilon} \cap L_{x';\epsilon}|x) \\
            = &\Pr[S\in (x',x), Y=1|X=x] \\
            = &\frac{e^\epsilon}{e^\epsilon+1}\Pr[S\in (x',x)],
        \end{align}
        and
        \begin{align}
            &Q_\epsilon^*(H_{x;\epsilon} \cap L_{x';\epsilon}|x') \\
            = &\Pr[S\in (x',x), Y=1|X=x'] \\
            = &\frac{1}{e^\epsilon+1}\Pr[S\in (x',x)].
        \end{align}
        Hence \eqref{eq:CS1HighPrivEquiv} also holds.
\end{itemize}

Thus, we conclude that \texttt{(CS1)} holds.

\section{Detailed Derivation of \eqref{eq:correctionImprovement}}
As in the proofs of Propositions~\ref{prop:DithSignUBCond} and~\ref{prop:dithSignMSE}, we use the law of total expectation and the independence of $S$ and $X$ to obtain
\begin{align}
    b_\pi(s) =& \mathbb{E}[Z-X\mid S=s] \\
    =& \int \mathbb{E}[Z-x|S=s,X=x] d\pi(x).
\end{align}

From \eqref{eq:expZcondOnSX}, we have
\begin{align}
     &\mathbb{E}[Z-x|S=s,X=x] \\
     =& s+ \frac{(e^\epsilon-1)A_\epsilon^*(s)}{e^\epsilon+1} \left(\mathbbm{1}(x \geq s)-\mathbbm{1}(x < s) \right) - x\\
     =& \frac{(e^\epsilon-1)A_\epsilon^*(s)}{e^\epsilon+1} \left(1-2\mathbbm{1}(x < s) \right)+s-x\\
     =& \frac{(e^\epsilon-1)\sqrt{s^2+\lambda_\epsilon}}{e^\epsilon+1} \left(1-2\mathbbm{1}(x < s) \right)+s-x.
\end{align}

Integrating the last expression with respect to $\pi$ and using $\int \mathbbm{1}(x<s)d\pi(x)=\Pr_\pi[X<s]$, we obtain \eqref{eq:correctionImprovement}.

\fi 

\end{document}